\documentclass[a4paper,UKenglish,11pt]{article}

\usepackage[a4paper,top=2cm,bottom=2cm,left=3cm,right=3cm,marginparwidth=1.75cm]{geometry}

\usepackage{varwidth}
\usepackage{authblk}

\usepackage{lipsum}
\usepackage{amsfonts}
\usepackage{graphicx}
\usepackage{epstopdf}
\usepackage{algorithmic}
\usepackage{amssymb}
\usepackage{amsmath}

\usepackage{url}
\usepackage{hyperref}
\usepackage{cleveref}
\usepackage{textcomp}
\usepackage{xcolor}
\usepackage{tikz}
\usetikzlibrary{positioning}
\usetikzlibrary{shapes}
\usetikzlibrary{calc}
\usetikzlibrary{decorations.pathreplacing}
\usetikzlibrary{matrix}

\usepackage{lineno}

\usepackage{nicematrix}
\usepackage{multirow}

\usepackage{tkz-graph}
\usepackage{tabularx,lipsum,environ,amsmath,amssymb}

\usepackage[caption=false]{subfig} 
\usepackage{subfloat}

\usepackage{amsthm}
\usepackage{thmtools}

\theoremstyle{definition}
\newtheorem{remark}{Remark}

\newtheorem{definition}{Definition}
\newtheorem{example}{Example}

\theoremstyle{plain}
\newtheorem{theorem}{Theorem}
\newtheorem{corollary}{Corollary}
\newtheorem{lemma}{Lemma}
\newtheorem{proposition}{Proposition}

\newcommand{\SAT}{\textsc{Sat}}
\newcommand{\threeSAT}{\textsc{3-Sat}}
\newcommand{\gatoprune}{\#\textsc{Prune}}
\newcommand{\Good}{\textnormal{\textsf{Good}}}
\newcommand{\Goodk}{\textnormal{\textsf{Good}}_{\theta}}
\newcommand{\Goodmaj}{\textnormal{\textsf{Good}}_{>}}
\newcommand{\GN}{\textnormal{\textsf{GoodNeighbors}}}
\newcommand{\probaboots}{\textsc{Contagion-Probability}}
\newcommand{\probabootsmaj}{\textsc{Contagion-Probability-Maj}}
\newcommand{\probabootsk}{\textsc{Contagion-Probability-}\theta}
\newcommand{\posiboots}{\textsc{Good-Sequence}}
\newcommand{\posibootsk}{\textsc{Good-Sequence-}\theta}
\newcommand{\posibootsmaj}{\textsc{Good-Sequence-Maj}}
\newcommand{\FP}{\textbf{FP}}

\newcommand{\gatoP}{\textnormal{\#\textbf{P}}}
\newcommand{\cP}{\textnormal{\textbf{P}}}
\newcommand{\NP}{\textnormal{\textbf{NP}}}
\newcommand{\NC}{\textnormal{\textbf{NC}}}
\newcommand{\gatosat}{\#\textsc{Sat}}
\newcommand{\N}{\mathbb{N}}

\newcommand{\n}[1]{\overline{#1}}

\newcommand{\F}{\mathcal{F}}

\newcommand{\Hgrid}{\textsc{Ham-grid-3}}

\title{Is Probability Harder than Possibility? Complexity Dichotomies in Bootstrap Percolation\footnote{\textbf{Funding:} R.~Ascone is funded by ANR-24-CE48-7504 ALARICE and HORIZON-MSCA-2022-SE-01 101131549 ACANCOS. 
P.~Montealegre has received funding from FB210005, BASAL funds for centers of excellence from ANID-Chile, FONDECYT 1230599, STIC-AMSUD ECODIST AMSUD240005 and ANID-MILENIO-NCN2024\_103.}}

\author[1]{Rocco Ascone}
\author[2]{Pedro Montealegre}
\author[2]{Martín Ríos-Wilson}

\affil[1]{Aix Marseille University, CNRS, LIS, Marseille, France\\
\texttt{rocco.ascone@lis-lab.fr}}

\affil[2]{Facultad de Ingeniería y Ciencias, Universidad Adolfo Ibáñez, Santiago, Chile\\
\texttt{p.montealegre@uai.cl, martin.rios@uai.cl}}

\date{}

\begin{document}
\maketitle

\begin{abstract}
We study the computational complexity of predicting infections 
in Bootstrap Percolation under a random sequential updating 
scheme in which each node is updated at most once. Given a 
graph, an initial configuration, an objective node, and a 
time-span, we address two related problems: deciding whether 
the node can become infected within the prescribed time-span 
and computing the exact probability of this event. For every 
fixed positive uniform threshold $\theta$, we establish a 
complexity dichotomy for the counting problem: it is 
polynomial-time solvable on graphs of maximum degree at most 
$\theta+1$ and $\gatoP$-complete for larger degree bounds. 
The same complexity boundary holds for the decision problem 
when $\theta$ is greater then $2$. 
Interestingly, the disjunctive rule  ($\theta=1$) exhibits a different behaviour: the 
decision problem belongs to $\cP$ on arbitrary graphs, while
the counting problem is $\gatoP$-complete even on planar 
bipartite graphs of maximum degree three. Our tractability 
result extends to non-uniform threshold functions where at each node, the degree is less than or equal to the threshold plus one.
\end{abstract}


\section{Introduction}

\begingroup
\setlength{\emergencystretch}{2em}

\paragraph{The model.}

Consider a distributed system such as a cellular automaton, a neural network, or another message-passing network model. In these systems, each node of a graph is assigned a \emph{state}, which evolves in discrete time-steps according to local interactions. It is often assumed that all interactions take place simultaneously, so that the state of each node is updated according to a \emph{synchronous scheme}. Nevertheless, for several applications this assumption may be unrealistic. For instance, from a biological viewpoint \cite{cornforth2003artificial}, perfectly simultaneous interactions between cells are fairly rare. Dynamical properties of asynchronous update schemes have been widely studied in the context of Boolean networks, both from a theoretical viewpoint \cite{noual2018synchronism,remy2008graphic,richard2010negative} and in more applied settings \cite{mendes2018estimating,zheng2013efficient}. From a computational viewpoint, synchronous updating also requires coordination between the processors computing the states of the nodes. These observations motivate the study of alternative, asynchronous update schemes, which may be deterministic or randomised (see, for example, \cite{fates1997experimental,kitagawa1974cell,robert2012discrete,SCHONFISCH1999123}).

Given an initial condition, the choice of an updating order introduces an additional degree of freedom in the system, considerably increasing the number of possible trajectories. This makes exhaustive computational simulations impractical for large networks, often motivating mean-field analyses or other approximations \cite{amini2010bootstrap,janson2016bootstrap}. For instance, consider the \emph{fixed random sweep updating scheme} \cite{kitagawa1974cell,SCHONFISCH1999123}, in which a uniformly random permutation of the nodes is chosen initially and the nodes are updated sequentially according to that permutation. There are $n!$ possible updating orders on an $n$-node graph. In this paper, we consider the first sweep of this scheme, or a prefix thereof, so that each node is updated at most once.

We study the exact probability that a node becomes infected in the Bootstrap Percolation model under this updating scheme. Each node $u$ has a state in $\{0,1\}$ and a nonnegative integer threshold $\theta(u)$. When a node in state $0$ is updated, it changes to state $1$ if at least $\theta(u)$ of its neighbours are in state $1$; a node in state $1$ remains in that state. We refer to states $0$ and $1$ as \emph{healthy} and \emph{infected}, respectively. Two natural families of rules are uniform thresholds, where $\theta(u)=k$ for every node $u$, and strict majority, where $\theta(u)=\lfloor d_G(u)/2\rfloor+1$ and $d_G(u)$ denotes the degree of $u$ in $G$.

Bootstrap Percolation models have been studied in connection with various physical, social, and biological phenomena, such as magnetic properties of materials~\cite{chalupa1979bootstrap}, crystal growth~\cite{Gravner98,ulam}, alert spreading in distributed networks~\cite{treaster2006contagalert}, sand pile formation~\cite{formenti2019hard}, and disease spreading~\cite{balogh1998random}. More generally, threshold rules provide a simple framework for modelling propagation processes in networks, where the activation of a node depends on the number of previously activated neighbours.

Although freezing threshold dynamics reach the same eventual fixed point under every fair updating scheme, their transient behaviour may depend strongly on the updating order. In particular, determining whether a node can eventually become infected does not tell us how likely it is to become infected within a prescribed number of updates. This motivates studying not only the existence of successful updating sequences, but also the computational complexity of counting them.

\paragraph{Problem definition.}

The input of $\probaboots$ is a simple undirected graph $G$ with vertex set $[n]=\{1,\ldots,n\}$, a threshold function $\theta:[n]\to\N$, an initial configuration $x\in\{0,1\}^n$, an \emph{objective node} $v\in[n]$, and a positive integer $t\leq n$, called the \emph{time-span}. The task is to compute the exact probability that $v$ is in state $1$ after the first $t$ updates of a uniformly random permutation of the nodes. Since the dynamics is freezing, this is equivalent to asking whether $v$ reaches state $1$ within at most $t$ updates.

An injective function $\sigma:[t]\to V(G)$ is called a \emph{good sequence} if the objective node is in state $1$ after the updates prescribed by $\sigma$. Let $\Good(G,\theta,x,v,t)$ be the set of good sequences of the instance. The probability sought is therefore
\[
    \frac{|\Good(G,\theta,x,v,t)|}{n!/(n-t)!}.
\]
Indeed, all injective updating sequences of length $t$ are equally likely. Since the denominator can be computed in polynomial time and has polynomial bit length, computing this probability exactly and counting good sequences are polynomial-time equivalent. Throughout the paper, we use $\probaboots$ to denote the integer-valued counting problem.

We also study the associated decision problem, $\posiboots$, which receives the same input and asks whether there exists a good sequence, or equivalently whether the activation probability is positive. For a fixed uniform threshold $k$, we denote the corresponding restrictions by $\probabootsk$ and $\posibootsk$, respectively. We use $\probabootsmaj$ and $\posibootsmaj$ for their restrictions to the strict majority rule.

\paragraph{Computational complexity.}

The natural complexity classes for the two problems are $\FP$ and $\gatoP$ for counting, and $\cP$ and $\NP$ for decision. The class $\FP$ consists of functions computable by a deterministic Turing machine in polynomial time. The class $\gatoP$ consists of functions whose value is the number of accepting computation branches of a nondeterministic polynomial-time Turing machine, or equivalently the number of certificates accepted by a polynomial-time verifier. In particular, $\probaboots$ belongs to $\gatoP$ and $\posiboots$ belongs to $\NP$, since an injective updating sequence can be encoded unambiguously in polynomial size and its validity and outcome can be verified in polynomial time.

A function in $\gatoP$ is $\gatoP$-complete if every function in $\gatoP$ is polynomial-time Turing reducible to it. Thus, a polynomial-time algorithm for a $\gatoP$-complete function would imply $\FP=\gatoP$ (with $\FP$ restricted to nonnegative integer-valued functions), and in particular $\cP=\NP$.

An important feature of counting complexity is that the existence of a polynomial-time decision algorithm does not necessarily imply the existence of a polynomial-time counting algorithm. For instance, deciding whether a Boolean formula in $2$-CNF is satisfiable can be done in polynomial time, whereas counting its satisfying assignments is $\gatoP$-complete \cite{valiant1979complexity}. Another classical counting problem is counting Hamiltonian cycles. In this work, we use its restriction to grid graphs of maximum degree three, whose counting complexity follows from the ASP-completeness result in \cite{mithardnessgroup_et_al:LIPIcs.FUN.2024.23}.

\paragraph{Our results.}

We establish a complexity dichotomy for computing exact activation probabilities in asynchronous Bootstrap Percolation with a fixed uniform threshold, in terms of the threshold and the maximum degree of the underlying graph. We also characterise the complexity of deciding whether the activation probability is positive. The resulting classifications are summarised in Table~\ref{tab:theta_vs_Delta}.

\begin{figure}[t]
    \centering
    \renewcommand{\arraystretch}{1.9}
\begin{NiceTabular}[rules/color=[gray]{0.75}]{ c| c|  c| c| c| c |c |c}
\CodeBefore
\rectanglecolor{orange!15}{6-4}{6-8}
\rectanglecolor{red!15}{5-5}{5-8}
\rectanglecolor{red!15}{4-6}{4-8}
\rectanglecolor{red!15}{3-7}{3-8}
\rectanglecolor{red!15}{2-8}{2-8}
\rectanglecolor{green!15}{6-2}{6-3}
\rectanglecolor{green!15}{5-2}{5-4}
\rectanglecolor{green!15}{4-2}{4-5}
\rectanglecolor{green!15}{3-2}{3-6}
\rectanglecolor{green!15}{2-2}{2-7}
\Body
    \Block{1-8}{\phantom{asdf} Counting / Decision} \\
   5  & & & & & & & \\
   \hline
   4  &  & & & & & & \\
   \hline
   3  &  & & & & & & \\
   \hline
   2  &  & & & & & & \\
   \hline
   1  &  &   &  & & & & \\
   \hline
    \Block{}{ \raisebox{0.5ex}{$\theta$} \\ \raisebox{-0.5ex}{$\Delta$} } &1 & 2 & 3 &  4& 5& 6& 7
\CodeAfter 
\tikz \draw[gray!75] (8-|1) -- (7-|2);
\tikz{
\node (B1) at (2-|9) {};
\node (C1bis) at (6-|9) {};
\node (D3bis) at (6-|5) {};
\node (C1) at (7-|9) {};
\node (D1) at (7-|4) {};
\node (D2) at (6-|4) {};
\node (D3) at (6-|5) {};
\node (A1) at (5-|5) {};
\node (A2) at (5-|6) {};
\node (A3) at (4-|6) {};
\node (A4) at (4-|7) {};
\node (A5) at (3-|7) {};
\node (A6) at (3-|8) {};
\node (A7) at (2-|8) {};
\draw [black,thick]   (D1.center) -- (D2.center) --(D3.center) --(A1.center) -- (A2.center) -- (A3.center)  -- (A4.center) -- (A5.center)  -- (A6.center) -- (A7.center) ;
\node at (5.5-|7) {\footnotesize {\gatoP-c} / {\NP-c}};
\draw [black,thick]   (C1bis.center) -- (D3bis.center);
\node at (6.5-|6) {\footnotesize {\gatoP-c} / {\cP}};

}
\tikz \node at (4.5-|4.3) {\footnotesize {\FP} / {\cP}};
\end{NiceTabular}
    \caption{We represent how $\probaboots$ and $\posiboots$ scale for different uniform threshold rule $\theta$ on graphs of bounded degree $\Delta$. The abbreviations $\gatoP$-c and $\NP$-c stand for $\gatoP$-complete and $\NP$-complete.}
    \label{tab:theta_vs_Delta} 
\end{figure}

Our first result concerns the decision problem. By a polynomial-time reduction from $\threeSAT$, we show that $\posiboots$ with uniform threshold two is $\NP$-complete even on graphs of maximum degree four (Theorem~\ref{th:Delta4-theta2_NPhard}). This implies $\NP$-completeness for every fixed uniform threshold $\theta\geq 2$ on graphs of maximum degree at most $\theta+2$ (Corollary~\ref{cor:uniform-NP_hardness}). The strict-majority decision hardness result for graphs of maximum degree five, established in \cite[Theorem 7]{goles2020complexity}, is also recovered.

Our second result concerns the counting problem under the simplest nontrivial threshold rule, namely uniform threshold one. In this case, $\posiboots$ can be solved in polynomial time on arbitrary graphs: a good sequence exists if and only if the objective node is at distance at most $t$ from some initially infected node. Nevertheless, $\probaboots$ is $\gatoP$-complete even on planar bipartite graphs of maximum degree three, with a single initially infected vertex (Theorem~\ref{thm:or-degree-three}). The reduction is from counting Hamiltonian cycles in grid graphs of maximum degree three. It relies on a characterisation of successful updating sequences in terms of temporally ordered paths, together with a modular extraction technique on subdivisions of the input graph and the Chinese remainder theorem. This yields a separation between the decision and counting complexities of activation under the threshold-one rule.

By simulating the threshold-one dynamics with initially infected leaves, we extend this hardness result to every fixed uniform threshold $\theta\geq 1$ on planar bipartite graphs of maximum degree at most $\theta+2$ (Corollary~\ref{cor:uniform-hardness}).
We also obtain $\gatoP$-completeness for strict majority on planar bipartite graphs of maximum degree at most five (Corollary~\ref{cor:majority-five}), extending previous result achieving $\gatoP$-hardness for unbounded degree~\cite{book2022computingprob}. 
All our counting hardness results are under polynomial-time Turing reductions.

Our third result provides a polynomial-time algorithm for a more general family of threshold rules.
In Theorem~\ref{thm:threshold_fp}, we show that $\probaboots$ belongs to $\FP$ whenever
\begin{equation*}
    d_G(u)\leq\theta(u)+1
    \qquad\text{for every }u\in V(G).
\end{equation*}
In particular, the thresholds may depend on the node, and the maximum degree need not be bounded by a constant. The algorithm relies on a structural characterisation of successful updating sequences using rooted trees and their pruning sequences, which can be counted in polynomial time.

\begin{table}[bth]
    \centering
    \renewcommand{\arraystretch}{1.25}
    \caption{Complexity classification for fixed uniform thresholds 
    $\theta \geq2$, where $\Delta$ denotes an upper bound on the maximum degree of $G$.
    Counting completeness holds under polynomial-time Turing 
    reductions, even on planar bipartite graphs.}
    \small
    \begin{tabular}{lccc}
        \hline
        Threshold & Degree bound & Counting & Decision \\
        \hline
        $\theta \geq 1$ & $\Delta\leq \theta +1$ & $\FP$ & $\cP$ \\
        $\theta \geq2$ & $\Delta\geq \theta +2$ & $\gatoP$-complete & $\NP$-complete \\
        $\theta =1$ & $\Delta\geq 3$ & $\gatoP$-complete & $\cP$ \\
        \hline
    \end{tabular}
    \label{tab:theta_vs_Delta_theta2}
\end{table}

For uniform thresholds $\theta\geq1$, our algorithm applies to 
graphs of maximum degree at most $\theta+1$. Together with our 
hardness results, this establishes a complexity dichotomy 
for $\probaboots$. When $\theta\geq2$, the same complexity 
boundary holds for $\posiboots$, as summarised in 
Table~\ref{tab:theta_vs_Delta_theta2}.

The case $\theta=1$ is particularly interesting, as it 
corresponds to the disjunctive (OR) rule, which is linear 
over the Boolean semiring. In this case, $\posiboots$ 
belongs to $\cP$ on arbitrary graphs, since it amounts 
to computing $(I+ A)^t$,
where $A$ is the adjacency matrix of the graph and $I$ is the identity matrix.  Despite this algebraic simplicity, 
computing the exact activation probability is 
$\gatoP$-complete even on planar bipartite graphs 
of maximum degree three (Theorem~\ref{thm:or-degree-three}).

As a further consequence of our results, we obtain a 
complexity dichotomy for the strict majority rule. Our 
algorithm recovers the polynomial-time result for graphs 
of maximum degree four~\cite{book2022computingprob}, while 
our hardness result establishes $\gatoP$-completeness 
even on planar bipartite graphs of maximum degree five. 
The same complexity boundary was previously established 
for the decision problem in~\cite{goles2020complexity}.

\paragraph{Previous work.}

The computational complexity of Bootstrap Percolation has previously been studied for the strict majority rule. In \cite{goles2013complexity}, the \textsc{Stability} problem consists of deciding, given a graph and an initial condition, whether an objective node eventually reaches state $1$ under synchronous Bootstrap Percolation dynamics. The problem is solvable in polynomial time, as the dynamics reach a fixed point after at most a linear number of synchronous time-steps. It is shown in \cite{goles2013complexity} that the problem belongs to $\NC$ on graphs of maximum degree at most four, and is $\cP$-complete on graphs of maximum degree at most five.

In \cite{goles2020complexity}, the authors study two related decision problems under asynchronous updating schemes: \textsc{Asynchronous Prediction}, which corresponds to $\posiboots$ for strict majority, and \textsc{Asynchronous Stability}, which asks whether the objective node eventually becomes infected. For a given initial condition, the strict majority Bootstrap Percolation dynamics reach the same fixed point under every fair updating scheme, making \textsc{Asynchronous Stability} equivalent to \textsc{Stability}. In contrast, \textsc{Asynchronous Prediction} is solvable in polynomial time on graphs of maximum degree at most four and is $\NP$-complete on graphs of maximum degree at most five. The exact counting problem for strict majority was studied in \cite{book2022computingprob}. The present work extends this line of research to general threshold functions, establishes sharp degree bounds for fixed uniform thresholds, and identifies a separation between counting and decision for threshold one.

\paragraph{Structure of the paper.}

In Section~\ref{sec:prelim}, we introduce the graph-theoretic, dynamical and complexity-theoretic preliminaries used throughout the paper. In Section~\ref{sec:grado5}, we establish the $\NP$-completeness of $\posiboots$ for uniform threshold two on graphs of maximum degree four and derive consequences for larger thresholds and strict majority. In Section~\ref{sec:gatoP-Delta-three}, we prove the $\gatoP$-completeness of $\probaboots$ for uniform threshold one on planar bipartite graphs of maximum degree three and extend it to other uniform thresholds and strict majority. In Section~\ref{sec:grado4}, we present a polynomial-time algorithm for threshold rules satisfying $d_G(u)\leq\theta(u)+1$ for every node. Finally, we conclude with a discussion of our results.

\par
\endgroup

\section{Preliminaries}
\label{sec:prelim}

\begingroup
\setlength{\emergencystretch}{3em}

In this section, we introduce the graph-theoretic, dynamical and complexity-theoretic notions used throughout the paper. We denote by $[n]$ the set $\{1,\ldots,n\}$ and by $\N$ the set of nonnegative integers.

\paragraph{Graph Terminology.}

A graph $G$ on $n$ vertices and $m$ edges is a pair $(V,E)$ such that $|V|=n$, $E\subseteq {V\choose 2}$ and $|E|=m$. All graphs in this article are simple and undirected. Unless otherwise specified, we take $V=[n]$ and use the terms vertex and node interchangeably. We denote the vertex and edge sets of $G$ by $V(G)$ and $E(G)$, respectively, and write $|G|$ for $|V(G)|$. Two nodes are \emph{adjacent} if they are the endpoints of an edge.

Given a graph $G=(V,E)$ and a vertex $v$, we call $N_G(v)=\{u\in V:\{u,v\}\in E\}$ the \emph{neighbourhood} of $v$ and $d_G(v)=|N_G(v)|$ its \emph{degree}. We write $N(v)$ or $d(v)$ when the context is clear. The maximum and minimum degrees of $G$ are denoted by $\Delta(G)$ and $\delta(G)$, respectively. Throughout the paper, a graph of maximum degree $d$ is understood to satisfy $\Delta(G)\leq d$.

For $S\subseteq V$, the \emph{subgraph induced by $S$} is the graph $G[S]=(S,E[S])$, where $E[S]=\{\{u,v\}\in E:u,v\in S\}$.

A \emph{path} $P$ in $G$ is a subgraph with vertex set $V(P)=\{v_1,\ldots,v_k\}$, where $k\geq1$ and the vertices are pairwise distinct, and edge set $E(P)=\{\{v_i,v_{i+1}\}:1\leq i<k\}$. We may denote $P$ by its associated sequence $v_1\cdots v_k$. The \emph{length} of a path is its number of edges. A \emph{cycle} is a subgraph with pairwise distinct vertices $v_1,\ldots,v_k$, where $k\geq3$, and edge set $\{\{v_i,v_{i+1}\}:1\leq i<k\}\cup\{\{v_k,v_1\}\}$.
A cycle is \emph{Hamiltonian} if it contains every vertex of $G$.

Two vertices $u$ and $v$ are \emph{connected} if there exists a path from $u$ to $v$. The maximal sets of pairwise connected vertices are called \emph{connected components}.

A graph without cycles is called \emph{acyclic}, and a connected acyclic graph is called a \emph{tree}. In a \emph{rooted tree}, we distinguish a vertex $r$, called its \emph{root}. A vertex of degree one is called a \emph{leaf}. Given two vertices $v,w$ of a rooted tree, we say that $w$ is an \emph{ancestor} (or \emph{ascendant}) of $v$ and that $v$ is a \emph{descendant} of $w$ if $w$ belongs to the unique path from $v$ to $r$. The ancestor relation defines a partial order on the vertices of the tree.

\paragraph{Asynchronous bootstrap percolation.}

Given a graph $G=([n],E)$, each node has one of two possible \emph{states}, denoted by $0$ and $1$ and called \emph{healthy} and \emph{infected}, respectively. A \emph{threshold function} $\theta:[n]\to\N$ assigns a nonnegative integer threshold to each node of $G$. A \emph{configuration} of $G$ is a vector $x=(x_1,\ldots,x_n)\in\{0,1\}^n$ assigning a state to each node.

We define the asynchronous bootstrap percolation dynamics starting from a configuration $x$, called the \emph{initial condition}. First, we fix a positive integer $t\leq n$, called the \emph{time-span}. Second, we fix an injective function $\sigma:[t]\to[n]$, called an \emph{updating sequence}. The \emph{trajectory} of $(x,\sigma,t)$ is the sequence of configurations $x^\sigma(0),\ldots,x^\sigma(t)$, where $x^\sigma(0)=x$ and, for each $0\leq k<t$ and $i\in[n]$,
\begin{equation*}
x_i^\sigma(k+1)=
\begin{cases}

1 & \text{if } x_i^\sigma(k) = 1,\\
\\
 1, & \text{if } i=\sigma(k+1) \text{ and } \displaystyle\sum_{j\in N(i)}x_j^\sigma(k)\geq\theta(i),\\
 0, & \text{if } i=\sigma(k+1) \text{ and } \displaystyle\sum_{j\in N(i)}x_j^\sigma(k)<\theta(i),\\
 x_i^\sigma(k), & \text{if } i\neq\sigma(k+1).
\end{cases}
\end{equation*}

In other words, at time-step $k+1$, only the state of node $\sigma(k+1)$ may change. If this node is already infected, it remains infected; otherwise, it becomes infected if and only if at least $\theta(\sigma(k+1))$ of its neighbours are infected at time $k$. See Figure~\ref{fig:exa_update} for an example.

For arbitrary threshold functions, we may assume without loss of generality that $\theta(i)\leq d_G(i)+1$ for every $i\in[n]$. Indeed, any larger threshold can be replaced by $d_G(i)+1$ without changing the dynamics. In particular, all thresholds are bounded by $\Delta(G)+1$. If the threshold is uniform, truncating it at $\Delta(G)+1$ instead preserves uniformity as well as the dynamics.

Fix a graph $G=([n],E)$, a threshold function $\theta$, a vertex $v\in[n]$, a configuration $x$ and a time-span $t$. We say that an updating sequence $\sigma$ \emph{activates} $v$ if $x_v^\sigma(t)=1$. In this case, $\sigma$ is called a \emph{good sequence} for the instance. We denote the set of good sequences by $\Good(G,\theta,x,v,t)$. When the context is clear, we omit the parameters. We say that $v$ is \emph{stable} for the given instance if $\Good=\emptyset$, and \emph{unstable} otherwise. See Figure~\ref{fig:no_path} for an example.

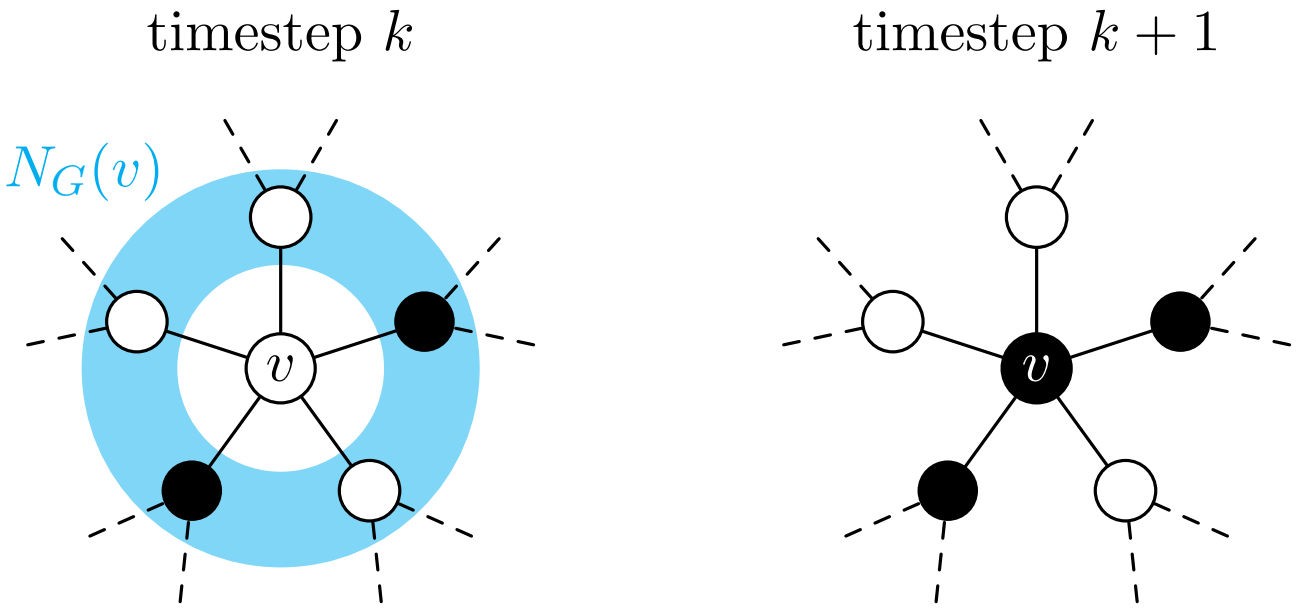
\begin{figure}
    \centering
    \begin{tikzpicture}[
    hollow/.style={circle,draw,inner sep=2pt, minimum size=4mm,fill=white},
    solid/.style={circle,fill,inner sep=2pt, minimum size=4mm},
    infected/.style={circle,draw,inner sep=2pt, minimum size=4mm,fill=black,text=white},
    every path/.style={line cap=round,semithick}
    ]
    \node[hollow] (v) at (0,0) {$v$};

    \node at ($(v)+(0,2.2)$) {timestep $k$};
    
    \draw[cyan,line width=18pt,rounded corners,draw opacity=0.5] (0,0) circle (1) node [cyan,yshift=1.3cm,xshift=-1.3cm] {$N_G(v)$};
    
    
    \foreach \angle in {-126,18}{
        \draw[dashed] ($(v)+(\angle:1)$) -- ++(\angle-30:0.8);
        \draw[dashed] ($(v)+(\angle:1)$) -- ++(\angle+30:0.8);
        \draw (v) --  ++(\angle:1) node[solid] {};
    }

    \foreach \angle in {90,162,-54}{
        \draw[dashed] ($(v)+(\angle:1)$) -- ++(\angle-30:0.8);
        \draw[dashed] ($(v)+(\angle:1)$) -- ++(\angle+30:0.8);
        \draw (v) --  ++(\angle:1) node[hollow] {};
    }

    \node[infected] (vinf) at (5,0) {$v$};

    \node at ($(vinf)+(0,2.2)$) {timestep $k+1$};

    \foreach \angle in {-126,18}
    {
        \draw[dashed] ($(vinf)+(\angle:1)$) -- ++(\angle-30:0.8);
        \draw[dashed] ($(vinf)+(\angle:1)$) -- ++(\angle+30:0.8);
        \draw (vinf) --  ++(\angle:1) node[solid] {};
    }
    
    \foreach \angle in {90,162,-54}
    {
        \draw[dashed] ($(vinf)+(\angle:1)$) -- ++(\angle-30:0.8);
        \draw[dashed] ($(vinf)+(\angle:1)$) -- ++(\angle+30:0.8);
        \draw (vinf) --  ++(\angle:1) node[hollow] {};
    }
    
    \end{tikzpicture}

    \caption{Let $v=\sigma(k+1)$ and $\theta(v)=2$. Infected and healthy nodes are represented by black and white nodes, respectively. At time $k$, exactly two neighbours of $v$ are infected. Thus $v$ becomes infected at time $k+1$ under threshold two. Under strict majority, however, $\theta(v)=\lfloor d_G(v)/2\rfloor+1=3$, so $v$ would remain healthy.}
    \label{fig:exa_update}
\end{figure}

\paragraph{Problem definition.}

As explained in the introduction, $\probaboots$ asks for the probability that an updating sequence of length $t$, chosen uniformly at random, is a good sequence. Its value is
\[
    \frac{|\Good(G,\theta,x,v,t)|}{n!/(n-t)!}.
\]
The denominator is computable in polynomial time and has polynomial bit length. Therefore, computing this probability exactly, represented as a rational number, is polynomial-time equivalent to computing its numerator. Throughout the paper, we use $\probaboots$ to denote the latter counting problem.

\medskip

 \noindent\fbox{
         \begin{minipage}{0.96\textwidth}
         \probaboots\\
        
         \vspace{-3mm}
         \begingroup
         \setlength{\tabcolsep}{2pt}
         \renewcommand{\arraystretch}{1.2}
         \begin{tabular}{rl}
         \bf{Input:}& $\bullet$ an $n$-node graph $G=([n],E)$;\\
                     & $\bullet$ a threshold function $\theta:[n]\to\N$;\\
                     & $\bullet$ a node $v\in[n]$; \\
                     & $\bullet$ an initial condition $x\in\{0,1\}^n$;\\
                     & $\bullet$ a positive integer $t\leq n$.\\
         \bf{Output:}& $|\Good(G,\theta,x,v,t)|$.  
         \end{tabular}
         \endgroup
        \end{minipage}
 }

\medskip

For a uniform threshold $\theta$, we write $\Goodk(G,x,v,t)$ for the set of good sequences. The corresponding counting problem is denoted by $\probabootsk$. For strict majority, where $\theta(u)=\lfloor d_G(u)/2\rfloor+1$ for every vertex $u$, we use $\Goodmaj(G,x,v,t)$ and $\probabootsmaj$.

We denote the associated decision problem by $\posiboots$. It asks whether there exists a good sequence for the given instance. For a uniform threshold $\theta$, we write $\posibootsk$. For strict majority, we write $\posibootsmaj$.

\paragraph{Elements of Computational Complexity.}

A \emph{functional problem} associated with a function $f:\{0,1\}^*\to\N$ is the task of computing $f(x)$ given an input string $x\in\{0,1\}^*$. Decision problems are a special case, corresponding to functions $f_L:\{0,1\}^*\to\{0,1\}$, where $f_L(x)=1$ if and only if $x$ belongs to a language $L$. We identify functions and languages with their associated computational problems.

A Turing machine solves a functional problem if it halts on every input $x$ with the binary representation of $f(x)$ on its output tape. Its time complexity is measured in the worst case as a function of the input length.

The class $\cP$ consists of decision problems solvable in polynomial time by a deterministic Turing machine, while $\NP$ consists of those solvable in polynomial time by a nondeterministic Turing machine~\cite{arora2009computational}. Equivalently, a language $L$ belongs to $\NP$ if there exist a polynomial $p$ and a polynomial-time verifier $V$ such that, for every input~$x$,
\[
    x\in L
    \quad\Longleftrightarrow\quad
    \exists y\in\{0,1\}^{p(|x|)}:\ V(x,y)\text{ accepts}.
\]
Such a string $y$ is called a \emph{certificate} for $x$.

Clearly, $\cP\subseteq\NP$, and it is widely conjectured that this inclusion is strict. A language $L'\in\NP$ is $\NP$-complete if every language $L\in\NP$ is polynomial-time many-one reducible to $L'$, that is, if there exists a polynomial-time computable function $f$ such that $x\in L$ if and only if $f(x)\in L'$.

The canonical $\NP$-complete problem is Boolean satisfiability ($\SAT$), which asks whether a given Boolean formula admits a satisfying truth assignment. This problem remains $\NP$-complete when restricted to formulas in conjunctive normal form with at most three literals per clause. We call this restriction $\threeSAT$.

\paragraph{The Complexity of Counting.}

The class $\FP$ consists of functions computable in polynomial time by a deterministic Turing machine. Throughout this paper, we restrict $\FP$ to nonnegative integer-valued functions.

A natural functional counterpart of a decision problem in $\NP$ is the task of counting its certificates. For instance, $\gatosat$ asks for the number of satisfying assignments of a Boolean formula.

The class $\gatoP$ consists of functions $f:\{0,1\}^*\to\N$ for which there exist a polynomial $p$ and a polynomial-time verifier $V$ such that, for every input $x$,
\[
    f(x)=\#\{y\in\{0,1\}^{p(|x|)}:\ V(x,y)\text{ accepts}\}.
\]
In particular, $\gatosat$ belongs to $\gatoP$. The problem $\probaboots$ also belongs to $\gatoP$: each injective updating sequence can be encoded by a unique polynomial-length certificate, and its validity and outcome can be verified in polynomial time.

Observe that $\FP\subseteq\gatoP$. Indeed, given $f\in\FP$, choose a polynomial $p$ such that $f(x)<2^{p(|x|)}$ for every $x$. A polynomial-time verifier can accept precisely those strings $y\in\{0,1\}^{p(|x|)}$ whose binary value is strictly smaller than $f(x)$. The number of accepted certificates is then exactly $f(x)$, including when $f(x)=0$.

It is conjectured that $\FP\neq\gatoP$. Their equality would imply $\cP=\NP$ and, by Toda's theorem, would imply the collapse of the polynomial hierarchy to $\cP$~\cite[Theorem 9.11]{arora2009computational}.

For a function $f:\{0,1\}^*\to\N$, we denote by $\FP^f$ the class of nonnegative integer-valued functions computable in polynomial time by a deterministic Turing machine with oracle access to $f$. An oracle query on input $z$ returns the binary representation of $f(z)$. For the counting functions considered here, oracle answers have polynomial bit length.

A function $g$ is \emph{polynomial-time Turing reducible} to $f$ if $g\in\FP^f$. A function $f\in\gatoP$ is $\gatoP$-complete if every function $g\in\gatoP$ is polynomial-time Turing reducible to $f$. A classical example is $\gatosat$~\cite[Theorem 9.7]{arora2009computational}.

Another classical $\NP$-complete problem is deciding whether a graph contains a Hamiltonian cycle. We will use the counting version of a restriction of this problem to grid graphs of maximum degree three. A grid graph is a finite vertex-induced subgraph of the infinite square grid.

\medskip

 \noindent\fbox{
         \begin{minipage}{0.96\textwidth}
         \Hgrid\\
        
         \vspace{-3mm}
         \begingroup
         \setlength{\tabcolsep}{2pt}
         \renewcommand{\arraystretch}{1.2}
         \begin{tabular}{rl}
         \bf{Input:}& a grid graph $G$ with $\Delta(G)\leq3$, specified by its grid coordinates.\\
         \bf{Output:}& Does $G$ contain a Hamiltonian cycle?  
         \end{tabular}
         \endgroup
        \end{minipage}
 }

\medskip

The problem of finding Hamiltonian cycles in such graphs is ASP-complete~\cite{mithardnessgroup_et_al:LIPIcs.FUN.2024.23}. In particular, the associated counting problem is $\gatoP$-complete. We denote it by $\#\Hgrid$. Here Hamiltonian cycles are counted as undirected edge sets, without distinguishing starting vertices or traversal directions.

\paragraph{The complexity of arithmetic computations.}

Our proofs require arithmetic operations on integers of polynomial bit length.
We record the following elementary observation for later use.

\begin{proposition}[{{\cite[Theorem 3.3]{shoup2009computational}}}]\label{prop:arithmeticcomplexity}
Addition, subtraction, multiplication and integer division (with nonzero divisor)
can be performed in time polynomial in the bit lengths of their operands.
Moreover, for integers $0\leq y\leq x\leq n$, both $x!$ and
$\binom{x}{y}$ can be computed in time polynomial in $n$.
\end{proposition}

\section{\NP-completeness of \posiboots-2}
\label{sec:grado5}
In this section, we reduce $\threeSAT$ to $\posiboots$-2 for graphs of maximum degree $4$ via a polynomial-time reduction.
Let $\F = C_1 \land C_2 \land \cdots \land C_m$ be a 3-CNF formula over the variables $z_1,\dots,z_n$.
For each clause $C_i$ we define the literals $\ell_1^i$, $\ell_2^i$ and $\ell_3^i$ such that $C_i=\ell_1^i \lor \ell_2^i \lor \ell_3^i$ with $\ell_1^i,\ell_2^i,\ell_3^i \in \{z_1,\lnot z_1,\dots,z_n,\lnot z_n\}$.
We define a graph $G[\F]$ on $N=2n(2m+2)+15m+2$ nodes, and an initial configuration $x[\F]\in \{0,1\}^N$, as follows.

We divide the construction of $G[\F]$ into two subgraphs $G_Z$ and $G_C$ with initial configurations $x_Z$ and $x_C$.
We start with the definition of $G_Z$.
For each variable $z_i$, we construct a gadget as in \Cref{fig:variable_gadget_theta2}.

\begin{figure}[tbhp] 
    \centering 
\subfloat[Gadget associated to the variable $z_i$.]{\label{fig:variable_gadget_theta2}
\begin{tikzpicture}[
    scale=1,
    hollow/.style={circle,draw,inner sep=0pt, minimum size=7mm},
    solid/.style={circle,fill,inner sep=2pt},
    every path/.style={line cap=round,semithick},
]

\pgfmathsetmacro{\hmax}{10}
\pgfmathsetmacro{\lmax}{0.8}
\pgfmathsetmacro{\laux}{0.9}

\draw[white,very thin] (-\lmax*2.5,2) rectangle (+\lmax*2.5,\hmax+2);


\node[hollow] (xi1) at (-\lmax,\hmax) {$z_{i}^1$};
\draw (xi1) --  ++(-\laux,0) node[solid] {};
\draw[dashed,gray] (xi1) --  ++(-\lmax*0.5,-0.5);

\node[hollow] (xi2) at (-\lmax,\hmax-1.2) {$z_{i}^2$};
\draw (xi2) --  ++(-\laux,0) node[solid] {};
\draw[dashed,gray] (xi2) --  ++(-\lmax*0.5,-0.5);

\node[hollow] (xim) at (-\lmax,\hmax-3) {$z_{i}^m$};
\draw (xim) --  ++(-\laux,0) node[solid] {};
\draw[dashed,gray] (xim) --  ++(-\lmax*0.5,-0.5);


\draw (xi1) -- (xi2); 
\draw (xi2) -- ++(0,-0.5);
\draw[dashed] (xi2)+(0,-0.5) -- ($(xim)+(0,0.6)$);
\draw (xim) -- ++(0,0.6);


\node[hollow] (nxi1) at (\lmax,\hmax) {$\overline{z}_{i}^1$};
\draw (nxi1) --  ++(\laux,0) node[solid] {};

\draw[dashed,gray] (nxi1) --  ++(\lmax*0.5,-0.5);

\node[hollow] (nxi2) at (\lmax,\hmax-1.2) {$\overline{z}_{i}^2$};
\draw (nxi2) --  ++(\laux,0) node[solid] {};
\draw[dashed,gray] (nxi2) --  ++(\lmax*0.5,-0.5);

\node[hollow] (nxim) at (\lmax,\hmax-3) {$\overline{z}_{i}^m$};
\draw (nxim) --  ++(\laux,0) node[solid] {};
\draw[dashed,gray] (nxim) --  ++(\lmax*0.5,-0.5);


\draw (nxi1) -- (nxi2); 
\draw (nxi2) -- ++(0,-0.5);
\draw[dashed] (nxi2)+(0,-0.5) -- ($(nxim)+(0,0.6)$);
\draw (nxim) -- ++(0,0.6);


\node[hollow] (xior) at (0,\hmax-4.5) {$z_{i}^\lor$};
\draw (xior) --  ++(-\laux,0) node[solid] {};

\draw (xior) -- (xim);
\draw (xior) -- (nxim);

\node[hollow] (xi) at (0,\hmax-5.7) {$z_{i}$};
\draw (xi) --  ++(-\laux,0) node[solid] {};

\draw (xi) -- (xior);


\node[hollow,gray,dashed] (xi11) at (-\lmax,\hmax-7) {$z_{i+1}^1$};
\draw[gray,dashed] (xi11) --  ++(-\laux,0) node[solid] {};

\node[hollow,gray,dashed] (nxi11) at (\lmax,\hmax-7) {$\overline{z}_{i+1}^1$};
\draw[gray,dashed] (nxi11) --  ++(\laux,0) node[solid] {};

\draw (xi) -- (xi11);
\draw (xi) -- (nxi11);

\draw[gray,dashed] (xi11) -- ++(0,-0.7);
\draw[gray,dashed] (nxi11) -- ++(0,-0.7);


\node[hollow,gray,dashed] (xpi) at (0,\hmax+1.2) {$z_{i-1}$};
\draw[gray,dashed] (xpi) --  ++(-\laux,0) node[solid] {};

\draw[gray,dashed] (xpi) -- (xi1);
\draw[gray,dashed] (xpi) -- (nxi1);

\draw[gray,dashed] (xpi) -- ++(0,0.7);

\end{tikzpicture}
    }
    \qquad \qquad
\subfloat[Gadget associated to the clause $\ell^1_i \lor \ell^2_i\lor \ell^3_i$.]{\label{fig:clause_gadget_theta2}
    \begin{tikzpicture}[
    scale=1,
    hollow/.style={circle,draw,inner sep=0pt, minimum size=7mm},
    solid/.style={circle,fill,inner sep=2pt},
    every path/.style={line cap=round,semithick},
]

\pgfmathsetmacro{\hmax}{10}
\pgfmathsetmacro{\lmax}{1.2}
\pgfmathsetmacro{\laux}{0.9}

\draw[white,very thin] (-\lmax*2,-\hmax*.5) rectangle (+\lmax*2,\hmax*.5);


\node[hollow] (ciin) at (0,2) {$C_{i}^{\text{in}}$};
\draw (ciin) --  ++(-\laux,0) node[solid] {};

\node[hollow] (inleft) at (-\lmax,1) {$C_{i}^{\text{l-in}}$};
\draw (inleft) --  ++(-\laux,0) node[solid] {};
\node[hollow] (inright) at (\lmax,1) {$C_{i}^{\text{r-in}}$};
\draw (inright) --  ++(\laux,0) node[solid] {};

\node[hollow] (outleft) at (-\lmax,-1) {$C_{i}^{\text{l-out}}$};
\draw (outleft) --  ++(-\laux,0) node[solid] {};
\node[hollow] (outright) at (\lmax,-1) {$C_{i}^{\text{r-out}}$};
\draw (outright) --  ++(\laux,0) node[solid] {};

\node[hollow] (li1) at (-2*\lmax,0) {$\ell_{i}^{1}$};
\draw[dashed,gray] (li1) --  ++(-\lmax*0.5,0.5);

\node[hollow] (li2) at (0,0) {$\ell_{i}^{2}$};
\draw[dashed,gray] (li2) --  ++(0,0.7);

\node[hollow] (li3) at (+2*\lmax,0) {$\ell_{i}^{3}$};
\draw[dashed,gray] (li3) --  ++(\lmax*0.5,0.5);

\node[hollow] (ciout) at (0,-2) {$C_{i}^{\text{out}}$};
\draw (ciout) --  ++(-\laux,0) node[solid] {};

\draw (ciin) -- (inleft);
\draw (ciin) -- (inright);
\draw (inleft) -- (li1);
\draw (inleft) -- (li2);
\draw (inright) -- (li3);
\draw (outleft) -- (li1);
\draw (outleft) -- (li2);
\draw (outright) -- (li3);
\draw (ciout) -- (outleft);
\draw (ciout) -- (outright);


\node[hollow,dashed,gray] (ci1in) at (0,-3.2) {$C_{i+1}^{\text{in}}$};
\draw[dashed,gray] (ci1in) --  ++(-\laux,0) node[solid] {};

\draw (ciout) -- (ci1in);
\draw[dashed,gray] (ci1in) --  ++(\lmax*0.5,-0.5);
\draw[dashed,gray] (ci1in) --  ++(-\lmax*0.5,-0.5);

\node[hollow,dashed,gray] (ci1out) at (0,3.2) {$C_{i-1}^{\text{out}}$};
\draw[dashed,gray] (ci1out) --  ++(-\laux,0) node[solid] {};

\draw[dashed,gray] (ci1out) -- (ciin);
\draw[dashed,gray] (ci1out) --  ++(\lmax*0.5,0.5);
\draw[dashed,gray] (ci1out) --  ++(-\lmax*0.5,0.5);

\end{tikzpicture}
    } 
    \caption{Examples of variables and clauses gadgets for $\theta= 2$ and $\Delta =4$. Dashed arrows represent nodes or edges connecting other gadgets.} 
    \label{fig:variable_clause_gadgets_theta2_Delta4} 
\end{figure}
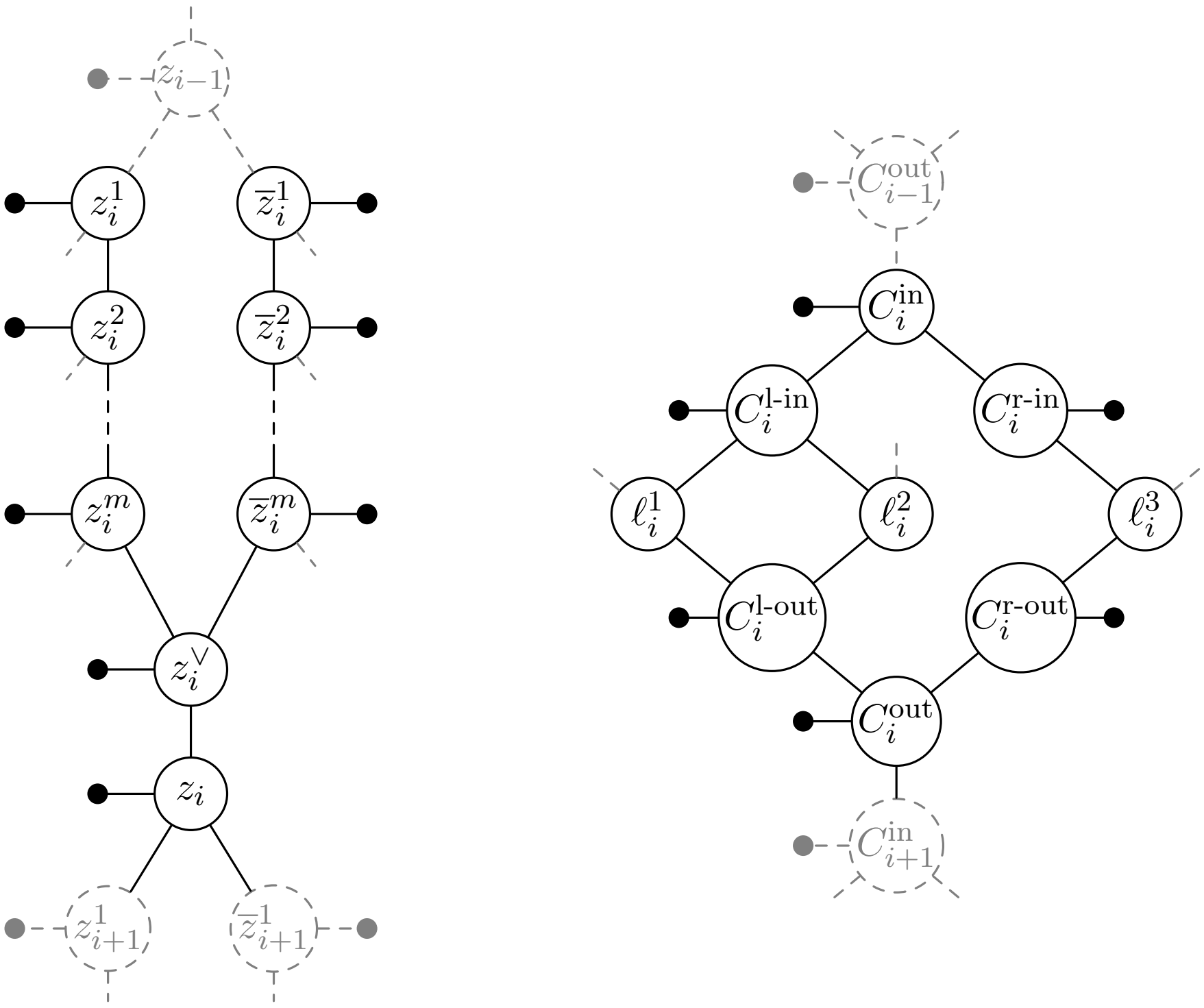

The gadget is given by $2m+2$ initially healthy nodes, each one connected to one infected auxiliary node.
We give a name only to the initially healthy nodes, namely $z_i^1,\dots,z_i^m,\n{z}_i^1,\dots,\n{z}_i^m, z_i^\lor,z_i$.
We add the following edges: $(z_i^j,z_i^{j+1})$ and $(\n{z}_i^j,\n{z}_i^{j+1})$ for all $j\in [m-1]$. 
Moreover, $z_i^m$ and $\n{z}_i^m$ are both connected to $z_i^\lor$ and $z_i^\lor$ is connected to $z_i$.
We connected all these gadgets sequentially, connecting $z_i$ to both $z_{i+1}^1$ and $\n{z}_{i+1}^1$ for each $i \in [n-1]$. 
Finally we add a node called \textit{source} to both $z_{1}^1$ and $\n{z}_{1}^1$, which is initially infected.
The sequential union of these gadgets gives us the graph $G_{Z}$ whose maximum degree is $4$ and $N_Z= 2n(2m+2)$ nodes.
This will be a subgraph of $G[\F]$ responsible for ensuring enough good updating sequences, as many as the truth assignments of $z_1,\dots,z_n$.
To allow correctness of the following proof, we will add a healthy node connected to $z_n$. 
Later this will be replaced by the first node in $G_C$.

\begin{remark}
    The general idea we want to achieve with our construction is to limit the possible updating scheme to work with paths in the graph.
    I.e., looking at the trajectory of the updating scheme, we can detect a sequence of unstable nodes (switching from $0$ to $1$) that form a path. 
    See Figure~\ref{fig:no_path} for an example where this is not true.
    Therefore, in our reductions, there are no possible combinatorial applications of multiple vertices together, as in the reduction proposed with unbounded degree in~\cite{book2022computingprob}.
\end{remark}

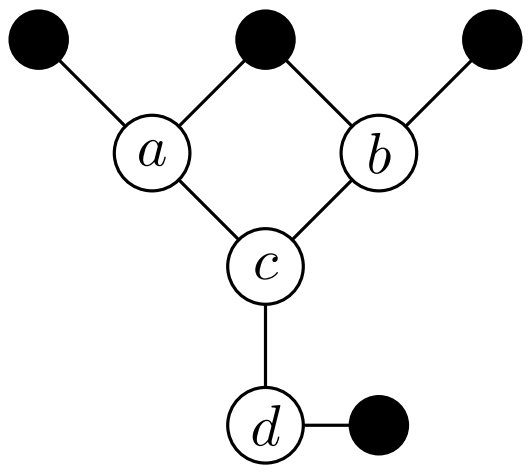
\begin{figure}
    \centering
    \begin{tikzpicture}[
    scale=1,
    hollow/.style={circle,draw,inner sep=0pt, minimum size=5mm},
    solid/.style={circle,fill,inner sep=2pt, minimum size=4mm},
    every path/.style={line cap=round,semithick}
    ]

\pgfmathsetmacro{\hmax}{18}
\pgfmathsetmacro{\laux}{0.7}



    
    \node[hollow] (a) at (-0.75,0) {$a$};
    
    \node[hollow] (b) at (0.75,0) {$b$};
    
    \draw (a) --  ++(0.75,+0.75) node[solid] {};
    \draw (a) --  ++(-0.75,+0.75) node[solid] {};

    \draw (b) --  ++(-0.75,+0.75);
    \draw (b) --  ++(0.75,+0.75) node[solid] {};
    
    \node[hollow] (c) at (0,-0.75)  {$c$};
    \draw (a) -- (c);
    \draw (b) -- (c); {};

    \node[hollow] (d) at (0,-1.8)  {$d$};
    \draw (d) --  ++(0.75,0) node[solid] {};
    \draw (d) -- (c);

    \end{tikzpicture}
    \caption{$\Good_2(G,x,d,3) = \varnothing$ since to activate $d$ we need to first infect $c$, and to do so we need at least $3$ timesteps.
    On the other hand, $\Good_2(G,x,d,4) = \{(a,b,c,d),(b,a,c,d)\}$ and none of them is a path.}
    \label{fig:no_path}
\end{figure}


\begin{lemma}
    \label{lem:G_Z_truth-assignments}
    $\Good_2(G_Z,x_Z,z_n,t_Z)$ with $t_Z(n)=n(m+2)$ is in one-to-one correspondence with all the truth-assignments of $z_1,\dots,z_n$.
\end{lemma}
\begin{proof}
        Let $T:\{z_1,\dots,z_n\} \to \{0,1\}$ be a truth-assignment. 
        Then we can define an updating sequence $\sigma_T:[t] \to [N_Z]$ such that for all $i\in[n]$ and for all $j\in[m]$
        \begin{equation*}
            \sigma_T((i-1)(m+2)+j) = \begin{cases}
                z_i^j & \text{if } \quad  T(z_i) = 1\\
                \n{z}_i^j & \text{if }  \quad T(z_i) = 0
            \end{cases}
        \end{equation*}
        and for all $i\in[n]$, $\sigma_T(i(m+2)-1) = z_i^\lor$ and $\sigma_T(i(m+2)) = z_i$.
        It is possible to verify that $\sigma_T\in \Good_2(G_Z,x_Z,z_n,t(n))$.

        Now we will prove by induction that there exists no good updating sequence using time-span $t_i < t_Z(i)=i(m+2)$ and each updating sequence $\Good(G_Z,x_Z,z_i,t(i))$, corresponds to a truth-assignment of $z_1,\dots,z_i$.
        Let us start with the base case $i=1$.
        Remark that updating any node in a $j$th variable's gadget, with $j>i$, without before updating $z_i$, will not change the current configuration.
        Therefore, any good updating sequence for $z_1$ can be reduced to a sequence that updates only initially healthy nodes in the first gadget.
        We remark that $\Good_2(G_Z,x_Z,z_1,t)=\varnothing$ for any $t<m+2$, since in $t$ time span we can at maximum successfully update the node $z_1^t$ or $\n{z}_1^t$.
        Therefore in time $t(1) = m+2$ we have only two sequences in $\Good_2(G_Z,x_Z,z_1,t(1))$, one updating in order the the elements $z_i^1, \dots, z_1^m,z_1^\lor, z_1$ and the other $\n{z}_i^1, \dots, \n{z}_1^m,z_1^\lor, z_1$. These two sequences correspond to the two possible assignments of $z_1$.
        For the inductive case $i\Rightarrow i+1$, we can deduce that from any good sequence for $z_{i+1}$ we can extract a subsequence that gives a good updating of $z_{i}$.
        But to successfully update $z_i$ we need at least $i(m+2)$ time steps, therefore any $\sigma \in \Good_2(G_Z,x_Z,z_{i+1},t(i+1))$ is given by a sequence $\sigma_i \in \Good_2(G_Z,x_Z,z_{i},t(i))$ concatenated with the sequence $z_{i+1}^1, \dots, z_{i+1}^m,z_{i+1}^\lor, z_{i+1}$ or the sequence $\n{z}_{i+1}^1, \dots, \n{z}_{i+1}^m,z_{i+1}^\lor, z_{i+1}$.
    \end{proof}

Now that we have a way to \emph{generate} all possible assignments, we need another subgraph $G_C$ to actually evaluate the formula $\F$ and reach a target node if and only if we have a satisfying assignment.
We construct a second type of gadget for each $C_i=\ell_i^1 \lor \ell_i^2\lor \ell_i^3$ as in \Cref{fig:clause_gadget_theta2}.
These gadgets are given by $15$ nodes each.
For each gadget, we name only $9$ nodes: $C_i^{\text{in}}$, $C_i^{\text{l-in}}$, $C_i^{\text{r-in}}$,  $C_i^{\text{out}}$, $C_i^{\text{l-out}}$, $C_i^{\text{r-out}}$, $\ell_i^1$, $\ell_i^2$ and $\ell_i^3$.
We connect one initially infected node to $C_i^{\text{in}}$, $C_i^{\text{l-in}}$, $C_i^{\text{r-in}}$,  $C_i^{\text{out}}$, $C_i^{\text{l-out}}$ and $C_i^{\text{r-out}}$.
Furthermore, we connect both $\ell_i^1$ and $\ell_i^2$ to $C_i^{\text{l-in}}$ and $C_i^{\text{l-out}}$.
Similarly, we connect $\ell_i^3$ to $C_i^{\text{r-in}}$ and $C_i^{\text{r-out}}$.
We sequentially connect these gadgets via adding an edge between $C_i^{\text{out}}$ and $C_{i+1}^{\text{in}}$ for each $i\in[m-1]$.
The node $C_m^{\text{out}}$ will be called \emph{target} and denoted by $v[\F]$.
We call the resulting graph $G_{C}$.

Now we are ready to construct the final graph $G[\F]$ joining $G_{Z}$ and $G_C$ as follows.
We connect the node $z_n$ to $C_1^{\text{in}}$, and we connect each literal $\ell_i^r=z_k$ (resp. $\ell_i^r=\neg z_k$) to $z_k^i$ (resp. $\n{z}^i_k$).
We can safely assume that each literal does not appear more than once in each clause, so that we can ensure that there are enough $z_k^j$ (resp. $\n{z}_k^j$) for each appearance of $z_k$ (resp. $\lnot z_k$) in $\F$. 
In this way $\ell_i^r$ becomes infected if and only if $C_i^{\text{l-in}}$ (or $C_i^{\text{r-in}}$ if $i=3$) is infected and the node connected to $\ell_i^r$ is infected, i.e. the corresponding variable has an assignment satisfying $\ell_i^r$.
Furthermore, by the construction of $G_C$, $C_i^{\text{out}}$ can be infected if and only if at least one among $C_i^{\text{l-out}}$ or $C_i^{\text{r-out}}$ is active.
Moreover, $C_i^{\text{l-out}}$ is infected if and only if $\ell_i^1$ or $\ell_i^2$ are infected and $C_i^{\text{r-out}}$ is infected if and only if $\ell_i^3$ is infected.
Therefore, we can interpret that the gadget associated with $C_i$ evaluates the clause on the assignment previously chosen in the subgraph $G_Z$.
Remark that $G[\F]$ has maximum degree $4$.
See \Cref{fig:reduction_example_theta2} for an example of the explicit construction of the all graph $G[\F]$.

\begin{figure}[t!]
    \centering
\begin{tikzpicture}[
    scale=0.94,
    hollow/.style={font=\footnotesize,circle,draw,inner sep=0pt, minimum size=7mm},
    solid/.style={circle,fill,inner sep=2pt},
    every path/.style={line cap=round,semithick}
]
\draw[white] (0,0) -- ++(6,0); %
\draw[white] (0,0) -- ++(-6,0);

\pgfmathsetmacro{\hmax}{12.5}
\pgfmathsetmacro{\laux}{0.7}


\foreach \x in {1,2,3}{

    \pgfmathsetmacro{\h}{\hmax-\x * 3.5} 
    
    
    \foreach \n in {1,2}{
    \node[hollow] (x\x\n) at (-4+\n*1.5,\h) {$z_{\x}^\n$};
    }
    
    \draw (x\x1) -- (x\x2);
    
    \foreach \n in {1,2} {
        \draw (x\x\n) --  ++(0,\laux) node[solid] {};
    }
    
    
    \foreach \n in {1,2}{
    \node[hollow] (nx\x\n) at (4-\n*1.5,\h) {$\bar{z}_{\x}^\n$};
    }
    
    \draw (nx\x1) -- (nx\x2);
    
    \foreach \n in {1,2} {
        \draw (nx\x\n) --  ++(0,\laux) node[solid] {};
    }
}

\foreach \x in {1,2,3}{
    \pgfmathsetmacro{\h}{\hmax-\x * 3.5} 
    \pgfmathtruncatemacro{\xpone}{\x+1}
    
    \node[hollow] (x\x or) at (0,\h-1)  {$z_{\x}^{\lor}$};
    \draw (x\x2) -- (x\x or);
    \draw (nx\x2) -- (x\x or);
    \draw (x\x or) --  ++(-\laux,0) node[solid] {};

    \node[hollow] (x\x) at (0,\h-2)  {$z_{\x}$};
    \draw (x\x) -- (x\x or);
    \draw (x\x) --  ++(-\laux,0) node[solid] {};
}

\foreach \x in {1,2}{
    \pgfmathsetmacro{\h}{\hmax-\x * 3.5} 
    \pgfmathtruncatemacro{\xpone}{\x+1}

    \draw (x\x) -- ++(-0.5,-0.5) -- ($(x\xpone1)+ (-0.5,1)$) -- ($(x\xpone1)+ (-0.5,0)$)-- (x\xpone1);
    \draw (x\x) -- ++(0.5,-0.5) -- ($(nx\xpone1)+ (0.5,1)$)  -- ($(nx\xpone1)+ (+0.5,0)$) -- (nx\xpone1);
}

\node[solid] (in) at (0,\hmax-2) {};
\draw (in) -- ++(-0.5,-0.5) -- ($(x11)+ (-0.5,1)$) -- ($(x11)+ (-0.5,0)$) -- (x11);
\draw (in) -- ++(0.5,-0.5) -- ($(nx11)+ (0.5,1)$) -- ($(nx11)+ (0.5,0)$) -- (nx11);


\foreach \c in {1,2}{
    \pgfmathsetmacro{\h}{3.8-4.8*\c}
    \pgfmathtruncatemacro{\cmone}{\c-1}
    
    \node[hollow] (c\c in) at (0,\h) {$C_{\c}^{\text{in}}$};
    \draw (c\c in) --  ++(-\laux,0) node[solid] {};

    \node[hollow] (cin\c left) at (-1,\h-0.9) {$C_{\c}^{\text{l-in}}$};
    \draw (cin\c left) --  ++(-\laux,0) node[solid] {};
    \node[hollow] (cin\c right) at (1,\h-0.9) {$C_{\c}^{\text{r-in}}$};
    \draw (cin\c right) --  ++(\laux,0) node[solid] {};

    \draw (c\c in) -- (cin\c left);
    \draw (c\c in) -- (cin\c right);
    
    \node[hollow] (c\c 1) at (-2,\h-1.8) {$\ell_{\c}^{1}$};
    \node[hollow] (c\c 2) at (0,\h-1.8) {$\ell_{\c}^{2}$};
    \draw (cin\c left) -- (c\c 1);
    \draw (cin\c left) -- (c\c 2);

    \node[hollow] (c\c 3) at (+2,\h-1.8) {$\ell_{\c}^{3}$};
    \draw (cin\c right) -- (c\c 3);

    \node[hollow] (cout\c left) at (-1,\h-2.7) {$C_{\c}^{\text{l-out}}$};
    \draw (cout\c left) --  ++(-\laux,0) node[solid] {};
    \draw (cout\c left) -- (c\c 1);
    \draw (cout\c left) -- (c\c 2);
    
    \node[hollow] (cout\c right) at (1,\h-2.7) {$C_{\c}^{\text{r-out}}$};
    \draw (cout\c right) --  ++(\laux,0) node[solid] {};
    \draw (cout\c right) -- (c\c 3);
    
    \node[hollow] (c\c out) at (0,\h-3.6) {$C_{\c}^{\text{out}}$};
    \draw (c\c out) --  ++(-\laux,0) node[solid] {};
    \draw (c\c out) -- (cout\c left);
    \draw (c\c out) -- (cout\c right);
}

\draw[dashed] (c1in) -- (x3);
\draw (c2in) -- (c1out);



\draw[dashed] (c11) to[out=135, in=-150] (x11); 
\draw[dashed] (c12) to[out=10,in=-60] (nx21);
\draw[dashed] (c13) to[out=45,in=-60] (nx31);

\draw[dashed] (c21) to[out=135, in=-150] (x12);
\draw[dashed] (c22) to[out=170, in=-150] (x22);
\draw[dashed] (c23) to[out=45, in=-10] (x32);

\end{tikzpicture}
\caption{Example of a full construction of the graph $G[\F]$ for $\F = (z_1 \lor \lnot z_2 \lor \lnot z_3) \land (z_1 \lor z_2 \lor z_3)$. Dashed edges connect the subgraph $G_Z$ with the subgraph $G_C$.}
\label{fig:reduction_example_theta2}
\end{figure}
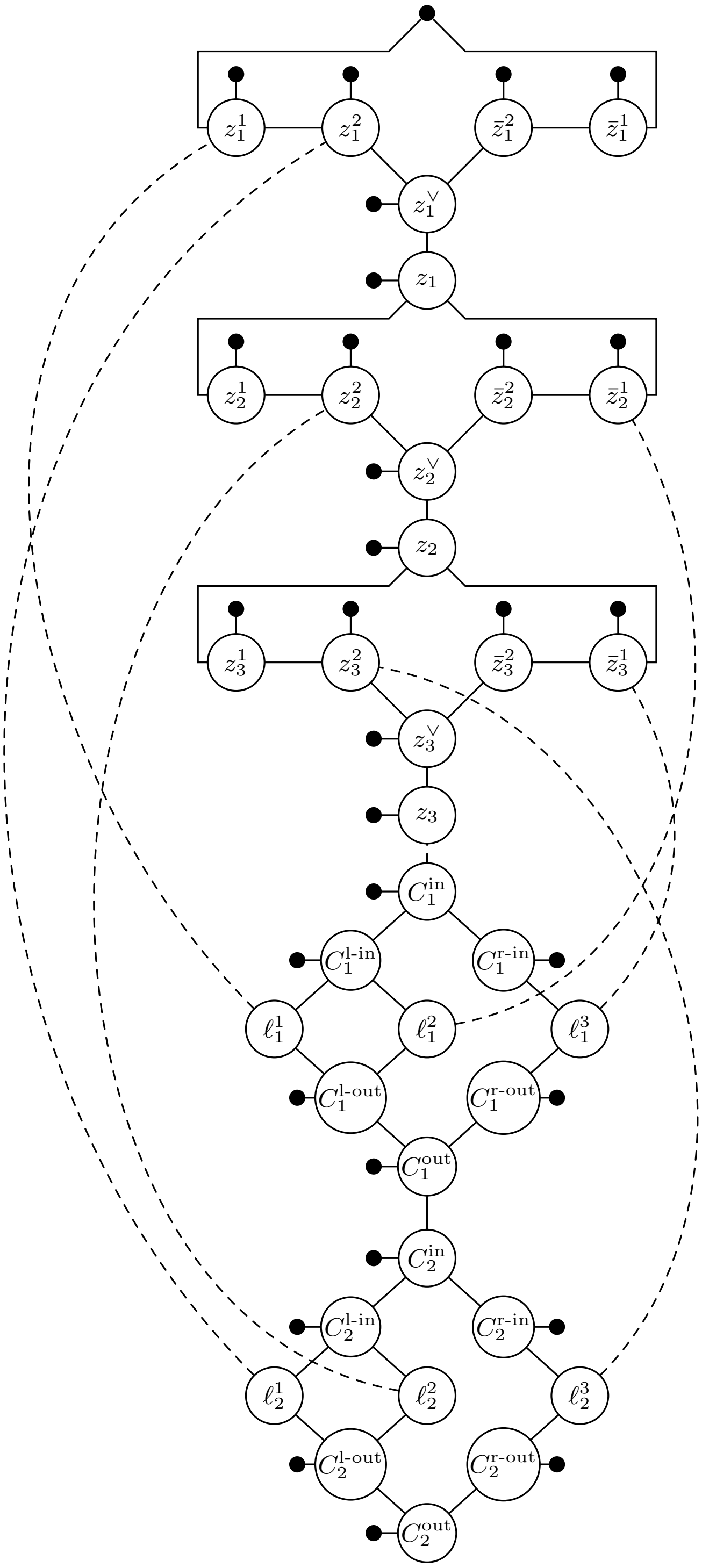

Now we want to establish which are the good sequences for the target node in $t[\F]=n(m+2)+5m$ time steps.
We define $\rho(\F)$ as the set of good sequences in $G[\F]$ for $v[\F]=C_m^{\text{out}}$ with time span $t[\F]$ and initial configuration $x[\F]$.

\begin{lemma}
    \label{lem:good_sequence_structure}
    If $\sigma \in \rho(\F)$, then $\sigma$ satisfies:
    \begin{itemize}
        \item for all $i\in[n]$, for all $j \in [m]$, $\sigma(i(m+2)+j) = z_i^j$ or $\sigma(i(m+1)+j) = \n{z}_i^j$;
        \item for all $i\in[n]$ $\sigma(i(m+2)+1) = z_i^\lor$ and $\sigma(i(m+2)+2) = z_i$;
        \item for all $k\in[m]$, $\sigma(n(m+2)+3k-4) = C_k^{in}$ and $\sigma(n(m+2)+5k) = C_k^{out}$.
    \end{itemize}
    
\end{lemma}
\begin{proof}
        The construction of $G_C$ implies that any good sequence must contain the following subsequence 
        \begin{equation*}
            z_1^\lor z_1\cdots z_n^\lor z_n C_1^{\text{in}} C_1^{\text{out}} \cdots C_m^{\text{in}} C_m^{\text{out}}.
        \end{equation*}
        This follows from the fact that we cannot infect any element in the $(j+1)$-th clause gadget without first infecting $C_j^{\text{out}}$; and we cannot infect $C_j^{\text{out}}$ before  $C_j^{\text{in}}$.
        By the proof of Lemma~\ref{lem:G_Z_truth-assignments}, we know that to infect $z_n$ we need at least $n(m+2)$ steps and also that the first two points of our statement are true.
        To prove the last point, notice that $2m$ time steps are required only to infect all $C_i^{\text{out}}$s and  $C_i^{\text{in}}$s. 
        Hence, we have $3m$ time steps left, $3$ for each clause.
        If $C_i^{\text{in}}$ is infected we have only $3$ way to propagate the infection also to $C_i^{\text{out}}$ in $3$ time steps, that is via one of the the following sequences $C_i^{\text{l-in}} \ell_i^1 C_i^{\text{l-out}}$ or $C_i^{\text{l-in}} \ell_i^2 C_i^{\text{l-out}}$ or $C_i^{\text{r-in}} \ell_i^3 C_i^{\text{r-out}}$.
        Remark that the literals node can be infected if and only if its corresponding variable is correctly assigned a true or false value.
        Therefore, a good sequence, after the infection of $z_n$, must infect each clause gadget in the following subsequence $C_i^{\text{in}} \ell_i^r C_i^{\text{out}}$ for some $r\in\{1,2,3\}$.
        The statement follows.
    \end{proof}

Let $\varphi(\F)$ the set of truth-assignments satisfying $\F$.

\begin{lemma}
    Every $\sigma \in \rho(\F)$ induces a truth-assignment in $\varphi(\F)$. For every $y\in \varphi(\F)$, there exists $\sigma \in \rho(\F)$ that induces $y$.
\end{lemma}

\begin{proof}
    Let $\sigma$ be a good sequence in $\rho(\F)$. Lemma~\ref{lem:good_sequence_structure} implies that in a good sequence every clause node is infected, implying that, in the assignment derived from the subgraph $G_Z$, each clause has at least one satisfied literal.
    We deduce that $\sigma$ induces a truth-assignment satisfying $\F$. 
    Conversely, let $y$ be a truth assignment in $ \varphi(\mathcal{F})$. 
    We can infect the nodes in $G_Z$ following $y$, and then update the clause gadgets accordingly. 
    This produces a sequence in $\rho(\F)$. 
\end{proof}

From previous lemmata, the main result of this section follows.

\begin{theorem}
    \label{th:Delta4-theta2_NPhard}
	$\posiboots$-\textnormal{2} is \textnormal{\NP}-complete even for graphs of maximum degree~$4$.
\end{theorem}

\begin{corollary}
\label{cor:uniform-NP_hardness}
For every fixed integer $\theta\geq2$, $\posibootsk$ with uniform threshold $\theta$ is \textnormal{\NP}-complete even on graphs with $\Delta\leq \theta+2$.
\end{corollary}
\begin{proof}
We can adapt the proof of Theorem~\ref{th:Delta4-theta2_NPhard} by attaching $\theta-2$ initially infected leaves to each named vertex of $G[\mathcal{F}]$.
The new graph has $\Delta\leq4+(\theta-2)=\theta+2$. 
As $\theta$ is fixed, the construction has polynomial size.
The new graph with uniform threshold $\theta$ behaves as $G[\mathcal{F}]$ with threshold $2$ on the original vertices.
\end{proof}

We can also obtain as a corollary a known result from \cite{goles2020complexity}.

\begin{corollary}
\label{cor:majority-five_NPhard}
 $\posibootsmaj$ is \textnormal{\NP}-complete even on graphs of maximum degree five.
\end{corollary}
\begin{proof}
    We can adapt the proof of Theorem~\ref{th:Delta4-theta2_NPhard} attaching to every named vertex another initially infected auxiliary vertex.
    The majority rule in the new graph behaves as $G[\mathcal{F}]$ with threshold $2$ on the original vertices.
\end{proof}

Observe that Lemma~\ref{lem:good_sequence_structure} implies that for each truth-assignment  $y\in \varphi(\F)$, there might be several good sequences $\sigma\in\rho(\F)$. 
The exact number of those good sequences depends on the number of clauses that are fully satisfied by $y$.
Following a similar argument as proposed in \cite{book2022computingprob} and Valiant~\cite{valiant1979complexity}, one can prove that the counting version of the problem, i.e. $\probaboots$-2 for graphs of maximum degree $4$, is $\gatoP$-complete.
We will retrieve this result as a corollary in \Cref{sec:gatoP-Delta-three}, which uses a reduction from counting Hamiltonian cycles.

\section{$\gatoP$-completeness for degree three and threshold $1$}
\label{sec:gatoP-Delta-three}

For the uniform threshold $\theta=1$, a vertex changes from zero to one at its update precisely when at least one neighbour is already infected. 

\begin{lemma}
\label{lem:temporal-path}
Let $G$ be a graph, and let $s$ be the unique initially infected vertex and $v\ne s$ the initially healthy objective vertex.
An injective updating sequence $\sigma$ activates $v$ if and only if there is a path $s=u_0,u_1,\ldots,u_k=v$ whose vertices $u_1,\ldots,u_k$ all occur in $\sigma$ in this order, not necessarily consecutively.
\end{lemma}
\begin{proof}
If the path exists, $u_1$ becomes infected when updated because $s$ is initially infected.
Inductively, the update of $u_i$ infects it because $u_{i-1}$ was already infected; thus $v=u_k$ is infected.

Conversely, suppose $v$ becomes infected.
At its unique update, it must have an infected neighbour. 
If that neighbour is not initially infected, it became infected at a strictly earlier update and likewise had an already infected neighbour. 
Following predecessors backwards strictly decreases update times, so no vertex can repeat. 
The chain terminates at the unique initial source $s$.
Reversing it yields the required path.
\end{proof}

\begin{corollary}
    $\posiboots$-\textnormal{1} can be solved in $\cP$.
\end{corollary}
\begin{proof}
    Let $(G,x,v,t)$ be instance for $\posiboots$-\textnormal{1}.
    To check whether a good sequence for $v$ exists, by the same reasoning as in Lemma~\ref{lem:temporal-path}, we need to check whether there is a path of length at most $t$ from $v$ to any vertex $w$ with $x_w=1$.
    
\end{proof}

Let $G=(V,E)$ be a connected graph with $n=|V|$, $m=|E|$, and two distinct vertices $s,v$.
For a positive integer $p$, let $G^{(p)}$ denote the \emph{$p$-subdivision} obtained by replacing each edge with a path of $p$ edges, using $p-1$ new vertices for each original edge. 
{See Figure~\ref{fig:exa_G_sub_paths}.}
The number of vertices in the $p$-subdivision is
\[
 N=|V(G^{(p)})|=n+(p-1)m.
\]
Let $\gamma_G(l)$ be the number of $s$--$v$ paths with exactly $l$ edges in $G$.
Let $x\in \{0,1\}^{N}$ be an assignment in $G^{(p)}$ such that $x_s=1$ and all other vertices are zero, and define, for all $1\leq l\leq n-1$,
\begin{equation*}
    \Gamma_G(p,l)=|\Good_1(G^{(p)},x,v,lp)|,
\end{equation*}
where the subscript $1$ specifies the uniform threshold-one rule.
Since $G$ is connected, \(m\geq n-1\), so
\[
 lp\leq(n-1)p\leq n+(p-1)m=N.
\]
The values of $\Gamma_G(p,l)$ are therefore valid.

\begin{figure}
    \centering
    \begin{tikzpicture}[
    scale=1,
    hollow/.style={circle,draw,inner sep=0pt, minimum size=5mm},
    hollowp/.style={circle,draw,fill=white,inner sep=0pt, minimum size=2mm},
    solid/.style={circle,fill,inner sep=2pt, minimum size=4mm},
    every path/.style={line cap=round,semithick},
    infected/.style={circle,draw,inner sep=2pt, minimum size=5mm,fill=black,text=white},
    ]

\pgfmathsetmacro{\l}{2}
\pgfmathsetmacro{\d}{0.6}
\pgfmathsetmacro{\laux}{0.7}



    
    {
    \node at (.5*\l,1.3*\l) {$G$};
    \node[infected] (s) at (0,\l) {$s$};
    \node[hollow] (a) at (\l,\l) {$a$};
    \node[hollow] (b) at (\l,0)  {$b$};
    \node[hollow] (v) at (0,0)  {$v$};
    
    \draw (a) -- (s);
    \draw (a) -- (b);
    \draw (b) -- (v);
    \draw (b) -- (s); 
    }
    {
    \coordinate (c) at (4,0);
    \node at ($(c)+(.5*\l,1.3*\l)$) {$G^{(p)}$};
    \node[infected] (s) at ($(c)+(0,\l)$) {$s$};
    \node[hollow] (a) at ($(c)+(\l,\l)$) {$a$};
    \node[hollow] (b) at ($(c)+(\l,0)$)  {$b$};
    \node[hollow] (v) at ($(c)+(0,0)$)  {$v$};

    \draw[dashed] ($(s)+(\d,0)$) -- ($(a)+(-\d,0)$);
    \draw (s) -- ($(s)+(\d,0)$) node[hollowp]{};
    \draw (a) -- ($(a)+(-\d,0)$) node[hollowp]{};

    \draw[dashed] ($(v)+(\d,0)$) -- ($(b)+(-\d,0)$);
    \draw (v) -- ($(v)+(\d,0)$) node[hollowp]{};
    \draw (b) -- ($(b)+(-\d,0)$) node[hollowp]{};
    
    \draw[dashed] ($(s)+(-45:\d)$) -- ($(b)+(180-45:\d)$);
    \draw (s) -- ($(s)+(-45:\d)$) node[hollowp]{};
    \draw (b) -- ($(b)+(180-45:\d)$) node[hollowp]{};

    \draw[dashed] ($(a)+(-90:\d)$) -- ($(b)+(90:\d)$);
    \draw (a) -- ($(a)+(-90:\d)$) node[hollowp]{};
    \draw (b) -- ($(b)+(90:\d)$) node[hollowp]{};

    \draw[decorate, decoration={brace, amplitude=4pt}]
    ($(a)+(0.4,-\d)$) -- ($(b)+(0.4,\d)$)
    node[midway, right=4pt] {$p-1$};
    
    }

    \end{tikzpicture}
    \caption{Graph of Example~\ref{exa:path_count} and its $p$-subdivision.}
    \label{fig:exa_G_sub_paths}
\end{figure}
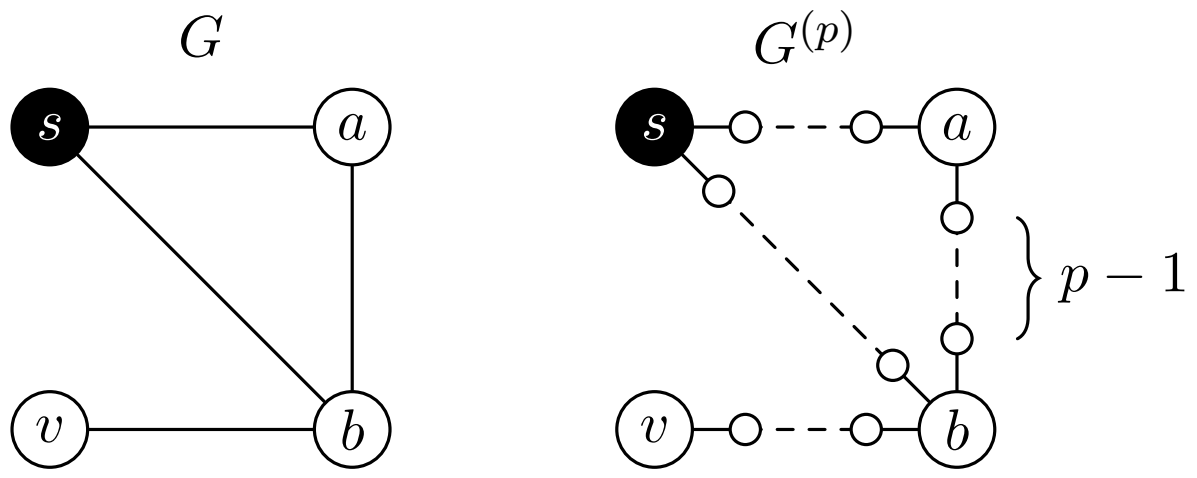

\begin{example}
    \label{exa:path_count}
    Let $G = (V,E)$ with vertices $V = \{s,v,a,b\}$ and edges $E = \{\{a,s\},\{a,b\},\{s,b\},\{b,v\}\}$.
    The set of paths from $s$ to $v$ is $\mathcal{P} = \{P_1=sbv,P_2=sabv)\}$.
    Let $x \in \{0,1\}^4$ be a configuration such that $x_s=1$ and all the other nodes are healthy.
    By Lemma~\ref{lem:temporal-path}, each $\sigma \in \Good_1(G,x,v,t)$ is associated with a path between $s$ and $v$ of length at most $t$.
    Furthermore, every $s$-$v$ path in $G$ is in one-to-one correspondence with a $s$-$v$ path in $G^{(p)}$ where each edge is replaced by the corresponding $p-1$ path. 
    Let $l=3$, we want to prove that the number of length $3$ path in $\mathcal{P}$ is equal modulo $p$ to $|\Good_1(G^{(p)},x,v,3 p)|$.
    Let $S_{i}\subseteq \Good_1(G^{(p)},x,v,3 p)$ be the subsets of the good sequences that contain $P_i$ as a subsequence.
    Therefore, $|\Good_1(G^{(p)},x,v,\ell p)| = |S_1| + |S_2| - |S_1 \cap S_2|$.
    We can calculate $|S_1|$ in the following way.
    Remark that $|P_1| = 2$, thus we have $|P_1^{(p)}|= 2p$ and the relative positions of these vertices are fixed in any $\sigma \in S_1$. 
    Each $\sigma \in S_1$ has length $3p$, thus there are $p$ elements in $\sigma$ that to not belong $P_1^{(p)}$. 
    Since $|V^{(p)}| = 4p+1$, we have $|V^{(p)} \setminus P_1^{(p)}| = 2p+1$, and these vertices can appear in any order. 
    We obtain:
    \begin{equation*}
        |S_1| = \binom{3p}{2p} \frac{(2p+1)!}{(p+1)!} \equiv 0 \pmod p .
    \end{equation*}
    Instead $|S_2| = 1$, since there is only one update containing $P_2^{(p)}$ of length $3p$.
    We are left to compute $|S_1 \cap S_2|$.
    Any $\sigma \in S_1 \cap S_2$ is associated with a subsequence $\sigma'$ updating the vertices in the union of $P_1^{(p)}$ and $P_2^{(p)}$ (except for $s$, which is already infected).
    Therefore $K = 4p-1$ vertices in $\sigma$ are associated to this $\sigma'$.
    Thus there are $4p$ different updates having $\sigma'$ as a subsequence.
    This implies that $|S_1 \cap S_2|$ must be a multiple of $4p$.
    All in all $|\Good_1(G^{(p)},x,v,\ell p)| = |S_1| + |S_2| - |S_1 \cap S_2| \equiv 1 \pmod p$.
    Indeed, there is only one path of length $3$, that is $P_2$.
\end{example}

We can generalise the previous example in the following technical lemma.

\begin{lemma}
\label{lem:modular-extraction}
For every prime $p>m$ and every integer $1\leq l\leq n-1$,
\begin{equation*}
    \Gamma_G(p,l) \equiv\gamma_G(l)\pmod p.
\end{equation*}
\end{lemma}
\begin{proof}
Let $\mathcal{P}$ be the collection of all $s$--$v$ paths of $G$.
Each $s$--$v$ path in $G^{(p)}$ arises uniquely from a path in $\mathcal{P}$, because internal subdivision vertices have degree two and the terminals are original vertices.
For $P \in \mathcal{P}$, let $S_P(t)\subseteq \Good_1(G^{(p)},x,v,t)$ be the subset of length-$t$ good updating sequences containing $P^{(p)}$, except $s$, as a subsequence.
By Lemma~\ref{lem:temporal-path}, the good sequences are exactly
\begin{equation*}
    \Good_1(G^{(p)},x,v,t) = \bigcup_{P\in\mathcal P} S_P(t).
\end{equation*}
Therefore, by the inclusion–exclusion principle, we have
\begin{equation}
    \label{eq:inc-exc_principle}
    \Gamma_G(p,l) = \sum_{\varnothing \ne \mathcal{F} \subseteq \mathcal{P}} \Big\lvert\bigcap_{P \in \mathcal{F}} S_P(pl) \Big\rvert
\end{equation}
\emph{One path.} We start studying $|S_P(pl)|$ for a given $P \in \mathcal{P}$.
If $P$ has $k>l$ edges, then $S_P(pl)=\varnothing$,
because its subdivided copy requires $kp>lp$ distinct updates.
For $k\leq l$, choosing the $kp$ locations of its ordered vertices and filling the others gives
\begin{equation}
\label{eq:one-path}
 |S_P(lp)|=\binom{lp}{kp}\frac{(N-kp)!}{(N-lp)!}.
\end{equation}
If $k<l$, the ratio $\frac{(N-kp)!}{(N-lp)!} = (N-kp)(N-kp-1)\cdots(N-lp+1)$ is a product of $(l-k)p$ consecutive positive integers, and hence is divisible by $p$.
Thus $|S_P(lp)|\equiv0\pmod p$.
If $k=l$, every one of the $lp$ positions is occupied by a required path vertex in its unique
correct order, so $|S_P(lp)|=1$.
All in all,
\begin{equation}
    \label{eq:S_P}
    |S_P(lp)| \equiv
    \begin{cases}
        1 \pmod{p} & \text{if} \quad |P|= l;\\
        0 \pmod{p} & \text{otherwise}
    \end{cases}
\end{equation}

\emph{Two or more paths.} Let $\varnothing\ne\mathcal F\subseteq \mathcal P$ contain at least two distinct paths, and let $B$ be their union in $G$.
Let $n_B=|V(B)|$, $e_B=|E(B)|$, and
$\beta=e_B-n_B+1$.
The subgraph $B$ is connected and contains a cycle.
Therefore $e_B \ge n_B-1$, and thus
\begin{equation*}
 1\leq\beta\leq e_B\leq m<p.
\end{equation*}
All sequences in $\bigcap_{P\in\mathcal F}S_P(lp)$ must contain every vertex of $B^{(p)}$ except \(s\). 
The number of these required vertices is
\begin{equation*}
 k= |V(B^{(p)})|=(n_B-1)+(p-1)e_B=p e_B-\beta.
\end{equation*}
Hence $k\not\equiv0\pmod p$.
If $k>lp$, the intersection is empty. 
Otherwise, let $L_{\mathcal F}$ be the number of linear orders of these $k$ vertices satisfying every path's order constraint, with $L_{\mathcal F}=0$ if those constraints conflict.
Exactly as in \eqref{eq:one-path},
\begin{equation*}
 \left|\bigcap_{P\in\mathcal F}S_P(lp)\right|
 =\binom{lp}{k}\,L_{\mathcal F}\,
     \frac{(N-k)!}{(N-lp)!}.
\end{equation*}
The binomial coefficient is divisible by \(p\). 
Indeed, in the polynomial ring over $\mathbb{F}_p$ we have $(1+z)^{lp}=\bigl(1+z^p\bigr)^l\in\mathbb{F}_p[z]$, thus the coefficient of $z^k$ vanishes whenever $p\nmid k$.
Consequently, every intersection involving two or more distinct paths contributes zero modulo $p$.

Applying modulo $p$ to Equation~\ref{eq:inc-exc_principle}, all $|\mathcal{F}| \ge 2$ vanish, therefore 
\begin{equation*}
    \Gamma_G(p,l) \equiv \sum_{P \in \mathcal{P}} |S_P(pl)| \pmod{p}.
\end{equation*}
By Equation~\ref{eq:S_P}, $|S_P(pl)|$ contributes exactly one if $P$ is a path of length $l$, we obtain $\Gamma_G(p,l) \equiv\gamma_G(l)\pmod p$.
\end{proof}

The previous lemma will be crucial to prove that $\probaboots$-\textnormal{1} is $\gatoP$-hard.
We will build a Turing reduction from the $\Hgrid$ problem~\cite{mithardnessgroup_et_al:LIPIcs.FUN.2024.23}.
Recall that the input of $\Hgrid$ is an undirected grid graph of maximum degree three, and every grid graph is planar and bipartite.

\begin{theorem}
\label{thm:or-degree-three}
$\probaboots$-\textnormal{1} for uniform threshold one is $\textnormal{\gatoP}$-complete under polynomial-time Turing reductions, even when the graph is planar, bipartite, and has maximum degree three.
\end{theorem}
\begin{proof}
Let $Q$ be an instance of $\Hgrid$.
Consider the vertex $a\in V(Q)$ with minimum first coordinate and, among those, minimum second coordinate in the grid where $Q$ lies. 
This vertex has degree at most two.
If this vertex has degree below two, $Q$ has no Hamiltonian cycle, and we return zero directly. 
Otherwise, it has degree two, and each incident edge is forced in every Hamiltonian cycle. 
Let $ab \in E(Q)$ be such an edge, and construct a new graph $G$ from $Q$ by deleting the edge $ab$, introducing leaves $s,v$ and adding edges $sa$ and $bv$.
Every Hamiltonian cycle of $Q$ uses $ab$, so removing this edge and adding the two leaves gives a Hamiltonian path from $s$ to $v$ in $G$. 
Conversely, every Hamiltonian path from $s$ to $v$ uses both leaf edges and becomes a Hamiltonian cycle of $Q$ after removing $s,v$ and restoring $ab$. 
The graph $G$ is planar and bipartite, and has maximum degree three.
Let $n=|V(G)|$, $m=|E(G)|$.
W.l.o.g. we can assume $G$ to be connected; otherwise we return zero.

A Hamiltonian path from $s$ to $v$ has exactly $n-1$ edges, so we need to compute $\gamma_G(n-1)$.
For each prime $p>m$, build $G^{(p)}$ and query the counting oracle at time-span $t=p(n-1)$ to compute $\Gamma_G(p,n-1)$. 
By Lemma~\ref{lem:modular-extraction},
\[
 \Gamma_G(p,n-1)\equiv \gamma_G(n-1)\pmod p.
\]
By the prime number theorem~\cite[Section~5.5]{shoup2009computational},
we can construct in polynomial time a set of distinct primes
$p_1,\ldots,p_r>m$, each of polynomial magnitude in $n$, such that
\[
    \prod_{i=1}^{r}p_i>(n-2)!.
\]
Since $\gamma_G(n-1)\leq(n-2)!$, we can uniquely recover
its value in polynomial time from its residues modulo
these primes by using the Chinese remainder
theorem~\cite[Section~4.3]{shoup2009computational}.

Each subdivided graph $G^{(p_i)}$ has $n+(p_i-1)m$ vertices and maximum degree at most three; it remains planar and bipartite. 
The number of queries and the lengths of the oracle answers and arithmetic operations are polynomial in the size of $Q$.
This proves a polynomial-time Turing reduction and hence $\gatoP$-hardness.
\end{proof}

In the above proof, we required a unique initially infected vertex $s$.
The vertex $s$ and objective vertex $v$ may both be required to have degree one.

\begin{remark}
    Interestingly, even if $\posiboots$-\textnormal{1} can be solved in polynomial time, its counting version is $\gatoP$-Complete.
    This behaviour appears also on problems like 2SAT and its counting version \cite{valiant1979complexity}.
\end{remark}

\begin{corollary}
\label{cor:uniform-hardness}
For every fixed integer $\theta\geq1$, $\probabootsk$ with uniform threshold $\theta$ is $\textnormal{\gatoP}$-complete under polynomial-time Turing
reductions, even on planar bipartite graphs with
$\Delta\leq \theta+2$.
\end{corollary}
\begin{proof}
We proceed exactly as in Corollary~\ref{cor:uniform-NP_hardness}.
We adapt the proof of Theorem~\ref{thm:or-degree-three} by attaching $\theta-1$ initially infected leaves to each vertex of $G$.
The new graph has $\Delta\leq3+(\theta-1)=\theta+2$ and remains planar and bipartite since attaching leaves preserves both properties. 
As $\theta$ is fixed, the construction has polynomial size and we can retrieve the number of Hamiltonian cycles in the same way.
\end{proof}

\begin{corollary}
\label{cor:majority-five}
 $\probabootsmaj$ is $\gatoP$-complete under polynomial-time Turing reductions, even on planar bipartite graphs of maximum degree five.
\end{corollary}
\begin{proof}
We can adapt the proof of Theorem~\ref{thm:or-degree-three} as follows.
At each original vertex $u\in G$ of positive
degree $d$, attach precisely $d-1$ initially infected leaves.
The new degree at $u$ is $2d-1$, and its strict majority threshold is $d$.
Since exactly $d-1$ of its neighbours are permanently infected leaves, so one infected original neighbour is necessary and sufficient for an originally healthy $u$ to activate.
Thus the resulting strict-majority instance simulates the $1$-threshold network on the vertices of the original reduction.
The new maximum degree is at most
$\max_{1\leq d\leq3}(2d-1)=5$.
\end{proof}

\section{Polynomial time algorithm for freezing threshold rules}
\label{sec:grado4}
In this section, we extend the polynomial-time result in \cite{book2022computingprob} for freezing
majority to freezing threshold rules.
We show that $\probaboots$ belongs to \FP\ whenever
\begin{equation}
    \label{eq:d_le_theta1}
    d_G(u)\leq \theta(u)+1
    \qquad\text{for every }u\in V(G).
\end{equation}
The thresholds may depend on the node, and the maximum degree
need not be bounded by a constant.

\begin{remark}
    In fact, it is enough to impose the condition on the maximum degree only to the vertices that are initially healthy, as then we only work in $G[0]$. 
\end{remark}

Let $(G,\theta,x,v,t)$ be an instance for $\probaboots$.
If $x_v=1$, every updating sequence is good, and the answer is $n!/(n-t)!$.
Henceforth, we assume that $x_v=0$.
Remark that a healthy node $u$ becomes infected at its update if and only if at most $d_G(u)-\theta(u)$ of its neighbours remain healthy. 
Under our assumption~\ref{eq:d_le_theta1}, this bound
is one.

Let $G[0]$ be the subgraph induced by the initially healthy nodes, and let $G[0,v]$ be its connected component containing $v$.
For each neighbour $w$ of $v$ such that $x_w=0$, let $D_w$ be the vertex set of the connected component of $G[0,v]-v$ containing $w$.
When $x_w=1$, set $D_w=\emptyset$.

\begin{definition}[Good Branch]
\label{def:goodbranch}
For a neighbour $w$ of $v$ with $x_w=0$, we call $D_w$ a
\emph{good branch} if:
\begin{enumerate}
    \item $G[D_w]$ is a tree;
    \item $vw$ is the only edge between $v$ and $D_w$;
    \item $d_G(u)=\theta(u)+1$ for every $u\in D_w$.
\end{enumerate}
By convention, $D_w=\emptyset$ is a good branch when $x_w=1$.
We denote by $\GN(v)$ the set of neighbours of $v$ whose
corresponding branches are good.
\end{definition}

\begin{example}
    {Consider the graph in Figure~\ref{fig:no_path}.
    Let $v=d$ and its neighbour $w=c$, then $D_{w}$ is given by the vertices $a,b,c$, and it is a good branch for $v$.
    Remark that all sequences infecting $v$ must first infect $w$.
    We generalise this concept in the next results.
    }
\end{example}

The following result generalises Lemma~2 in \cite{goles2013complexity}.

\begin{proposition}
\label{prop:char2}
Let $w$ be an initially healthy neighbour of $v$.
There exists an injective updating sequence, of some length at most
$n$, that infects $w$ without updating $v$ if and only if $D_w$
is a good branch.
\end{proposition}

\begin{proof}
Recall that $x_v=0$ and that $d_G(u)\leq\theta(u)+1$ for every
node $u$. Consequently, if an initially healthy node $u$ becomes
infected while one of its neighbours is still healthy, then
$\theta(u)=d_G(u)-1$ and all its other neighbours are already
infected.

Suppose first that an injective updating sequence $\sigma$
infects $w$ without updating $v$. For each initially healthy
node $u$, let $\tau(u)$ be the step at which $u$ becomes infected,
and set $\tau(u)=+\infty$ if it never becomes infected during
$\sigma$. In particular, $\tau(w)<+\infty$ and $\tau(v)=+\infty$.

We first show that every node of $D_w$ becomes infected and
satisfies $\theta(u)=d_G(u)-1$. Fix $u\in D_w$, and choose
a path $w=u_0,u_1,\ldots,u_k=u$
in $G[D_w]$. Set $u_{-1}=v$. Starting with
$\tau(u_0)<\tau(u_{-1})$, we argue along this path.
Whenever $\tau(u_i)<\tau(u_{i-1})$, the node $u_{i-1}$ is still
healthy when $u_i$ becomes infected. By the observation above,
$\theta(u_i)=d_G(u_i)-1$ and all other neighbours of $u_i$
are already infected. 
If $i<k$, the path
ensures that $u_{i+1}\neq u_{i-1}$, so
$\tau(u_{i+1})<\tau(u_i)$. 
By induction, we prove the claim.
It also shows that each node of $D_w$ has a neighbour in
$D_w\cup\{v\}$ that is still healthy at its infection time.

Orient every edge of $G[D_w\cup\{v\}]$ from the endpoint with
smaller infection time to the endpoint with larger infection
time. 
This is well defined since infection times in $D_w$ are finite
and distinct, and $\tau(v)=+\infty$.
Each node of $D_w$ has at least one outgoing edge by the preceding
argument.
It has at most one outgoing edge because it cannot
become infected while two of its neighbours remain healthy.
Thus every node of $D_w$ has exactly one outgoing edge, whereas
$v$ has none.

Let $a$ be the number of edges between $v$ and $D_w$.
Counting outgoing edges gives
\[
    |E(G[D_w])|+a=|D_w|.
\]
Since $G[D_w]$ is connected and $w$ is a neighbour of $v$,
we have $|E(G[D_w])|\geq |D_w|-1$ and $a\geq1$.
Therefore
\[
    |E(G[D_w])|=|D_w|-1
    \qquad\text{and}\qquad
    a=1.
\]
It follows that $G[D_w]$ is a tree and that $vw$ is its unique
edge to $v$. Together with
$d_G(u)=\theta(u)+1$ for every $u\in D_w$, this proves that
$D_w$ is a good branch.

Conversely, suppose that $D_w$ is a good branch. Root
$G[D_w]$ at $w$ and update its nodes in an order in which every
child precedes its parent, leaving $v$ unchanged. This gives
an injective updating sequence of length $|D_w|\leq n-1$.

We prove inductively along this order that every updated node
becomes infected. Every neighbour of a node in $D_w$ that lies
outside $D_w\cup\{v\}$ is initially infected, since $D_w$ is
a component of $G[0,v]-v$. When a node $u$ is updated, its
children are already infected. Therefore, all its neighbours
except possibly its parent are infected, where the parent
of $w$ is understood to be $v$. Since
$\theta(u)=d_G(u)-1$, this update infects $u$.
In particular, the sequence infects $w$ without updating $v$.
\end{proof}

For each $S\subseteq\GN(v)$ with $|S|=\theta(v)$, define
\[
    T_S=
    G\left[\{v\}\cup\bigcup_{w\in S}D_w\right].
\]
The graph $T_S$ is a tree rooted at $v$, which we call a
\emph{good tree for $v$}.
Different sets $S$ may define the same tree, since some branches
may be empty. When $\theta(v)=0$, the set $S=\emptyset$ is allowed,
and $T_{\emptyset}$ is the singleton tree containing $v$.

\begin{definition}
Given a tree $T$ rooted at $r$, a \emph{pruning sequence} is a
bijection $\rho:[|T|]\rightarrow V(T)$ such that
$\rho^{-1}(u)>\rho^{-1}(z)$ whenever $u$ is a proper ancestor
of $z$. In particular, $\rho^{-1}(r)=|T|$.
The number of pruning sequences is denoted by $\gatoprune(T,r)$.
\end{definition}

\begin{lemma}
\label{lem:prunseq}
An updating sequence $\sigma:[t]\rightarrow V(G)$ is good
if and only if there exist $S\subseteq\GN(v)$ with
$|S|=\theta(v)$ and indices
\[
    1\leq s_1<\cdots<s_{|T_S|}\leq t
\]
such that $\rho(i)=\sigma(s_i)$ is a pruning sequence of $T_S$
rooted at $v$.
\end{lemma}

\begin{proof}
Suppose first that $\sigma$ is a good sequence. Since $x_v=0$
and $\sigma$ is injective, there is a unique step $s^*\in[t]$
at which $v$ is updated, and this update infects $v$.
Choose a set $S\subseteq N_G(v)$ of exactly $\theta(v)$
neighbours that are infected immediately before step~$s^*$.

For each $w\in S$ with $x_w=0$, the prefix of $\sigma$ of
length $s^*-1$ infects $w$ without updating $v$.
Proposition~\ref{prop:char2} therefore implies that $D_w$
is a good branch. If $x_w=1$, then $D_w=\emptyset$ is good
by convention. Thus $S\subseteq\GN(v)$, and $T_S$ is a good
tree for $v$.

Root $T_S$ at $v$. We claim that every node of $T_S$ other
than $v$ becomes infected before its parent.
For each nonempty selected branch $D_w$, its root $w$
becomes infected before $v$. Whenever a node $u$ of this
branch becomes infected before its parent, that parent is
still healthy at the infection time of $u$.
Since $\theta(u)=d_G(u)-1$, all other neighbours of $u$,
including its children, must already be infected.
Applying this argument down each selected branch proves
the claim and shows that all its nodes become infected
before step $s^*$.

Every node of $T_S$ is initially healthy, so it becomes
infected at its unique update under $\sigma$.
Let
\[
    s_1<\cdots<s_{|T_S|}=s^*
\]
be the positions at which the nodes of $T_S$ are updated.
The mapping $\rho(i)=\sigma(s_i)$ is a bijection onto $V(T_S)$.
By the preceding claim, every child precedes its parent
in this order, and hence every proper descendant precedes
its ancestors. Therefore $\rho$ is a pruning sequence of
$T_S$ rooted at $v$.

Conversely, suppose that such a set $S$ and such indices
exist. Since $\rho$ is a pruning sequence rooted at $v$,
we have $\sigma(s_{|T_S|})=v$.
We show inductively along $\rho$ that every node of
$T_S\setminus\{v\}$ becomes infected at its update.

Let $u\in T_S\setminus\{v\}$. All its children in $T_S$
occur earlier in $\rho$ and are therefore already infected.
Moreover, every neighbour of $u$ outside $T_S$ is initially
infected: the node $u$ belongs to a selected component $D_w$
of $G[0,v]-v$, and this component has no other initially
healthy neighbours outside it except for $v$.
Thus, at the update of $u$, only its parent in $T_S$
can remain healthy. Since $D_w$ is good,
$\theta(u)=d_G(u)-1$, and the update infects $u$.

It follows that, immediately before the update of $v$,
every neighbour in $S$ is infected. Indeed, each such
neighbour was either initially infected or is the root
of a selected nonempty branch and occurs before $v$
in $\rho$. As $|S|=\theta(v)$, the update of $v$ infects it.
Hence $\sigma$ is a good sequence.
\end{proof}

For a tree $T$ rooted at $r$ with $V(T)\subseteq V(G)$, define
\[
    \alpha(T,r,t)=
    \begin{cases}
        \displaystyle
        \binom{t}{|T|}\gatoprune(T,r)
        \frac{(n-|T|)!}{(n-t)!},
        &\text{if }|T|\leq t,\\[1ex]
        0,&\text{otherwise}.
    \end{cases}
\]

\begin{lemma}
\label{lem:alpha}
The value $\alpha(T,r,t)$ is the number of injective updating
sequences of length $t$ that contain a pruning sequence of $T$.
\end{lemma}

\begin{proof}
Let $k=|T|$. If $k>t$, no sequence of length $t$ can contain
all the nodes of $T$, so the required number is zero,
as specified by $\alpha(T,r,t)$.

Suppose that $k\leq t$. We first choose the $k$ positions
occupied by the nodes of $T$, which can be done in
$\binom{t}{k}$ ways. We then choose one of the
$\gatoprune(T,r)$ pruning sequences and place its nodes
in the chosen positions, preserving their order.

The remaining $t-k$ positions must be filled with distinct
nodes outside $T$. Since there are $n-k$ such nodes,
the number of choices is
\[
    \frac{(n-k)!}{(n-t)!}.
\]
Every choice yields an injective updating sequence containing
a pruning sequence of $T$. Conversely, injectivity ensures
that any such updating sequence uniquely determines the
positions occupied by $T$, their pruning order, and the
ordered nodes outside $T$. Hence no sequence is counted twice.

\end{proof}

Let
\[
    T^*=
    G\left[\{v\}\cup\bigcup_{w\in\GN(v)}D_w\right].
\]
When $\GN(v)=N_G(v)$, also define, for each $w\in N_G(v)$,
\[
    T_{-w}=
    G\left[
        \{v\}\cup
        \bigcup_{z\in N_G(v)\setminus\{w\}}D_z
    \right].
\]

\begin{lemma}
\label{lem:gatopred}
Let $(G,\theta,x,v,t)$ be an input for $\probaboots$ satisfying assumption~\ref{eq:d_le_theta1}.
Then:
\begin{enumerate}
    \item If $|\GN(v)|<\theta(v)$, then
    \[
        |\Good(G,\theta,x,v,t)|=0.
    \]

    \item If $|\GN(v)|=\theta(v)$, then
    \[
        |\Good(G,\theta,x,v,t)|=\alpha(T^*,v,t).
    \]

    \item If $|\GN(v)|>\theta(v)$, then
    $\GN(v)=N_G(v)$ and $d_G(v)=\theta(v)+1$. In this case,
    \[
        |\Good(G,\theta,x,v,t)|
        =
        \sum_{w\in N_G(v)}\alpha(T_{-w},v,t)
        -(d_G(v)-1)\alpha(T^*,v,t).
    \]
\end{enumerate}
\end{lemma}

\begin{proof}
If $|\GN(v)|<\theta(v)$, there is no subset of $\GN(v)$
of size $\theta(v)$. Lemma~\ref{lem:prunseq} therefore implies
that no updating sequence is good, proving the first statement.

If $|\GN(v)|=\theta(v)$, the only such subset is
$S=\GN(v)$, and its corresponding good tree is $T^*$.
By Lemma~\ref{lem:prunseq}, an updating sequence is good
if and only if it contains a pruning sequence of $T^*$.
Lemma~\ref{lem:alpha} then gives the second statement.

Suppose now that $|\GN(v)|>\theta(v)$, and write $d=d_G(v)$.
Since
\[
    \theta(v)<|\GN(v)|\leq d\leq\theta(v)+1,
\]
we have $|\GN(v)|=d=\theta(v)+1$ and $\GN(v)=N_G(v)$.
In particular, $d\geq1$, and every subset of $\GN(v)$
of size $\theta(v)$ is obtained by omitting one neighbour.

For each $w\in N_G(v)$, let $\mathcal{E}_w$ be the set
of injective updating sequences of length $t$ that contain
a pruning sequence of $T_{-w}$. Let $\mathcal{E}^*$ be
the analogous set for $T^*$. By Lemma~\ref{lem:prunseq},
the set of good sequences is
\[
    \bigcup_{w\in N_G(v)}\mathcal{E}_w.
\]
Moreover, $\mathcal{E}^*\subseteq\mathcal{E}_w$ for every $w$,
since restricting a pruning sequence of $T^*$ to $T_{-w}$
gives a pruning sequence of $T_{-w}$.

We claim that, for distinct $w,z\in N_G(v)$,
\[
    \mathcal{E}_w\cap\mathcal{E}_z=\mathcal{E}^*.
\]
One inclusion follows from the preceding observation.
For the other, suppose that $\sigma$ belongs to both
$\mathcal{E}_w$ and $\mathcal{E}_z$.
Every nonempty branch $D_y$ is contained in at least one
of $T_{-w}$ and $T_{-z}$. Hence all its nodes occur in
$\sigma$ before $v$, with each child preceding its parent.
The nonempty branches are pairwise disjoint and have
no edges between them, so these ordering requirements
are exactly those of a pruning sequence of $T^*$.
Thus $\sigma\in\mathcal{E}^*$, proving the claim.

Consequently, the sets
$\mathcal{E}_w\setminus\mathcal{E}^*$ are pairwise disjoint.
Since $d\geq1$, the union of the $\mathcal{E}_w$ is the
disjoint union of $\mathcal{E}^*$ and these differences.
Using Lemma~\ref{lem:alpha}, we obtain
\begin{align*}
    |\Good(G,\theta,x,v,t)|
    &=
    |\mathcal{E}^*|
    +\sum_{w\in N_G(v)}
        \bigl(|\mathcal{E}_w|-|\mathcal{E}^*|\bigr)\\
    &=
    \sum_{w\in N_G(v)}\alpha(T_{-w},v,t)
    -(d-1)\alpha(T^*,v,t).
\end{align*}
The argument also covers empty branches: if $D_w=\emptyset$,
then $T_{-w}=T^*$ and $\mathcal{E}_w=\mathcal{E}^*$,
so the corresponding set difference is empty.
\end{proof}

\begin{lemma}
\label{lem:gatoprune}
Given a tree $T$ rooted at $r$, for each $u\in V(T)$, let $T_u$ be the subtree
induced by $u$ and its proper descendants, rooted at $u$.
We have
\begin{equation*}
    \gatoprune(T,r) =
    \frac{|T_u|!}{\prod_{z\in V(T_u)}|T_z|}, 
\end{equation*}
and can be computed in time polynomial in $|T|$, without any
restriction on the maximum degree of $T$.
\end{lemma}

\begin{proof}
Put $m=|T|$ and let $u \in V(T)$.
If $u$ has no children, then $T_u$ consists of a single node
and $\gatoprune(T_u,u)=1$.

Let $w_1,\ldots,w_k$ be the children of $u$.
Every pruning sequence of $T_u$ ends with $u$, and its
restriction to each $T_{w_i}$ is a pruning sequence of that
subtree. Conversely, any interleaving of pruning sequences
of the child subtrees, preserving the order within each
subtree and followed by $u$, is a pruning sequence of $T_u$.
There are no ancestor relations between nodes in distinct
child subtrees.

After choosing a pruning sequence of each child subtree,
the number of ways to interleave them is the multinomial
coefficient
\[
    \frac{(|T_u|-1)!}{\prod_{i=1}^{k}|T_{w_i}|!}.
\]
Each pruning sequence determines these choices uniquely.
Therefore
\begin{equation}
\label{eqn:prunes}
    \gatoprune(T_u,u)
    =
    \frac{(|T_u|-1)!}{\prod_{i=1}^{k}|T_{w_i}|!}
    \prod_{i=1}^{k}\gatoprune(T_{w_i},w_i).
\end{equation}
The same formula holds for a leaf, with the usual convention
that an empty product equals one.

Compute the subtree sizes and evaluate this recurrence in
an order in which every child is processed before its parent.
Precomputing the factorials up to $m!$ and processing all nodes requires only polynomially many arithmetic operations.
Every pruning count is at most $m!$. Moreover,
\[
    \prod_{i=1}^{k}\gatoprune(T_{w_i},w_i)
    \leq
    \prod_{i=1}^{k}|T_{w_i}|!
    \leq (|T_u|-1)!,
\]
so the intermediate products also have
$O(m\log(m+1))$ bits. 
The factorial quotient in \eqref{eqn:prunes} is an integer, and all required arithmetic can be performed in polynomial time by Proposition~\ref{prop:arithmeticcomplexity}.
This proves the lemma
without any bound on the number of children of a node.

For completeness, induction in \eqref{eqn:prunes} also yields the equivalent formula
\[
    \gatoprune(T,r)
    =
    \frac{|T|!}{\prod_{u\in V(T)}|T_u|}.
\]
Indeed, substituting the formula for each child subtree
cancels the factors $|T_{w_i}|!$, leaving
\[
    \gatoprune(T_u,u)
    =
    \frac{(|T_u|-1)!}
         {\prod_{z\in V(T_u)\setminus\{u\}}|T_z|}
    =
    \frac{|T_u|!}{\prod_{z\in V(T_u)}|T_z|}.
\]
The single-node case starts the induction.
\end{proof}

\begin{theorem}
\label{thm:threshold_fp}
$\probaboots$ can be solved in $\cP$ whenever the threshold rules satisfy
$d_G(u)\leq\theta(u)+1$ for every node $u$.

\end{theorem}

\begin{proof}
Let $(G,x,\theta,v,t)$ be an input satisfying the assumptions of the theorem, and let $n=|V(G)|$. 
If $x_v=1$, the algorithm outputs $n!/(n-t)!$, since every updating sequence is good. Suppose henceforth that $x_v=0$. 

The algorithm computes the degrees in $G$, the graph $G[0,v]$,
and the connected components of $G[0,v]-v$. 
For each component $C$, it checks whether $G[C]$ is a tree, whether exactly one edge joins $C$ to $v$, and whether $d_G(u)=\theta(u)+1$ for every $u\in C$.
These tests identify the good branches according to Definition~\ref{def:goodbranch}. 
Together with the empty branches corresponding to initially infected neighbours, they determine $\GN(v)$.

If $|\GN(v)|<\theta(v)$, the algorithm outputs zero.
Otherwise, it constructs $T^*$. When $|\GN(v)|>\theta(v)$,
it also constructs $T_{-w}$ for each $w\in N_G(v)$.
For each required tree $T$, it sets $\alpha(T,v,t)=0$
if $|T|>t$. Otherwise, it computes $\gatoprune(T,v)$
using Lemma~\ref{lem:gatoprune} and evaluates $\alpha(T,v,t)$
from its definition. Finally, it outputs the expression
corresponding to the appropriate case of
Lemma~\ref{lem:gatopred}. That lemma guarantees that the
output is exactly $|\Good(G,\theta,x,v,t)|$.

We now verify that the running time is polynomial in the
input size. Computing the components, counting their edges
and their edges to $v$, and checking the threshold conditions
all take polynomial time. In particular, the threshold
comparisons take polynomial time in the lengths of their
binary encodings. The algorithm constructs at most
$d_G(v)+1\leq n$ trees, each with at most $n$ nodes.
By Lemma~\ref{lem:gatoprune}, their pruning counts can
therefore all be computed in polynomial time.

It remains to account for the arithmetic operations.
Factorials up to $n!$ can be precomputed in polynomial time,
and each has $O(n\log(n+1))$ bits. Every pruning count
is at most $n!$, and each value $\alpha(T,v,t)$ counts
injective sequences and is therefore also at most $n!$.
The intermediate products used to evaluate $\alpha$
involve only a constant number of factorials, binomial
coefficients, and pruning counts, so their bit lengths
are $O(n\log(n+1))$ as well. The final expression contains
at most $n$ counting terms, and its evaluation also uses
integers of polynomial bit length. 
Hence all the required arithmetic can be performed in polynomial time by Proposition~\ref{prop:arithmeticcomplexity}.
\end{proof}

\begin{corollary}
$\probabootsmaj$ can be solved in $\cP$ on graphs of maximum degree four.
\end{corollary}

\begin{proof}
For freezing strict majority, the threshold at each node $u$ is
\[
    \theta(u)=\left\lfloor\frac{d_G(u)}{2}\right\rfloor+1.
\]
Since $d_G(u)\leq4$, we have
\[
    d_G(u)-\theta(u)
    =
    \left\lceil\frac{d_G(u)}{2}\right\rceil-1
    \leq1.
\]
Thus $d_G(u)\leq\theta(u)+1$ for every node $u$,
and the result follows from Theorem~\ref{thm:threshold_fp}.
\end{proof}

\section{Discussion}
\label{sec:conclusion}

Our results show that the computational complexity of 
asynchronous Bootstrap Percolation is closely related to 
the difference between the degree of a node and its 
activation threshold. For uniform thresholds, this 
relationship gives rise to a sharp complexity boundary 
for both counting and decision, with the notable 
exception of the disjunctive rule.

Despite the simplicity of the uniform threshold $\theta=1$ and the existence 
of an efficient polynomial-time algorithm for the decision problem, computing the exact activation probability is $\gatoP$-complete even on planar bipartite graphs of maximum degree three.

A natural question is whether these probabilities can be efficiently approximated. 
Although additive approximations can be obtained by random sampling, multiplicative approximations are more challenging, as activation probabilities may be extremely small even on simple graphs.
For instance, under uniform $\theta=1$, the probability of infection propagating from one endpoint of an $n$-vertex path to the 
other within a complete sweep is $1/(n-1)!$, when only the first endpoint is initially infected.
This makes uniform random sampling unsuitable for efficient relative-error estimation in general. 
Does $\probaboots$ admit a fully polynomial randomised approximation scheme when $\theta=1$?

Another question concerns the role of the updating scheme in our complexity classification. 
Throughout this work, we have considered updating sequences in which each node is updated at most once. 
It would be interesting to determine whether the complexity dichotomies established here remain valid when nodes are sampled uniformly at random with replacement.

\section*{Declarations}

The authors began their collaboration in October 2025 through the ACANCOS project.

Generative AI tools, including ChatGPT 6.2, were used during the development of this work to assist in the exploration, formulation, and generalization of mathematical results. In particular, these tools assisted in the development of the results presented in Section~\ref{sec:grado4}, as well as in the formulation of preliminary versions of Lemma~\ref{lem:modular-extraction} and Theorem~\ref{thm:or-degree-three}. The first author chose not to use generative AI tools. All authors have reviewed and verified the final mathematical results and proofs and take full responsibility for the contents of this paper.

\bibliographystyle{plainurl}
\bibliography{references}

\end{document}